\documentclass[11pt]{article}
\usepackage{amsthm,amsmath,amsfonts,amssymb}
\usepackage{xcolor}
\usepackage{enumerate}
\usepackage{hyperref}
\usepackage{graphicx}
\usepackage{float}
\usepackage{authblk}

\usepackage{tikz}
\usetikzlibrary{arrows.meta}

\newtheorem{theorem}{Theorem}[section]
\newtheorem{lemma}[theorem]{Lemma}

\newtheorem{definition}[theorem]{Definition}
\newtheorem{corollary}[theorem]{Corollary}

\newtheorem{example}[theorem]{Example}

\newcommand{\etal}{{\em et al.}~}

\newcommand{\ignore}[1]{{}}
\newcommand{\bl}[1]{{\color{blue} #1}}

\newcommand{\ii}{\mathtt{i}}
\newcommand{\Q}{\mathbb{Q}}
\newcommand{\Z}{\mathbb{Z}}
\newcommand{\R}{\mathbb{R}}
\newcommand{\C}{\mathbb{C}}

\DeclareMathOperator{\Sp}{Sp} %spectrum
\DeclareMathOperator{\Tr}{Tr} %trace
\DeclareMathOperator{\Spn}{span} %span

\newcommand{\gc}[2]{#1 \square #2} %Generalized Cartesian product
\newcommand{\rt}[2]{#1 \circ #2} %Rooted product
\newcommand{\X}[1]{X^{(#1)}}
\newcommand{\cXa}{{\mathcal X}_{\alpha}}
\newcommand{\adj}[1]{A\left(#1\right)}
\newcommand{\la}[2]{{\lambda^{(#2)}_{#1}}} %eigenvalues of $\adj{\X{s}}$
\newcommand{\cX}{\mathcal{X}}
\newcommand{\Y}[2]{{Y_{#1 \backslash #2}}}
\newcommand{\zero}{{\mathbf 0}}
\newcommand{\ob}{\tilde{\beta}}

\newcommand{\bmat}[1]{\begin{bmatrix}#1\end{bmatrix}}

\title{Generalized Rooted Products Approximate Base Graph at Any Layer}
\author[1]{Addison Ballif\thanks{addisonballif@gmail.com}}
\author[1]{Ada Chan}
\affil[1]{Department of Mathematics and Statistics, York University}

\date{}

\begin{document}

\maketitle

\begin{abstract}
We study the continuous-time quantum walks on the generalized Cartesian product of graphs, viewed as a generalization of the rooted product that allows multiple base graphs.  We give sufficient conditions on the generalized
Cartesian product for layer-wise approximation of the quantum walk using any linear combination of the adjacency matrices of the base graphs as Hamiltonian.  Finally, we construct an infinite family of graphs that achieve layer-wise universal pretty good state transfer, layer-wise universal pretty good fractional revival, and layer-wise $\epsilon$-uniform mixing.
\end{abstract}

%%%%%%%%%%%%%%%%%%%%%%%%%%%%%%%%%%%%%%%%%%%%%%%%%%%%%%%%%%%%%%%%%%%%%%%%
%%%%%%%%%%%%%%%%%%%%%%%%%%%%%%%%%%%%%%%%%%%%%%%%%%%%%%%%%%%%%%%%%%%%%%%%
\section{Introduction}
\label{Section:Introduction}

The study of continuous-time quantum walk on graphs is inspired by unitary time evolution in quantum mechanics.
Let $X$ be a (weighted) graph with adjacency matrix $\adj{X}$. The evolution of the {\em continuous-time quantum walk on $X$} is governed by
the one parameter family of unitary transition matrices
\begin{equation*}
    U_X(t) := e^{\ii t \adj{X}}, \quad \text{for $t\in\R$.}
\end{equation*}
Since Bose proposed using state transfer on paths for quantum communications \cite{PhysRevLett.91.207901}, perfect state transfer has been studied extensively.
{\em Perfect state transfer} occurs from vertex $a$ to vertex $b$ at time $\tau$ if $\left\vert U_x(\tau)_{a,b}\right\vert = 1$.  Graphs with perfect state transfer are rare \cite[Corollary 10.2]{GODSIL2012129}, in fact, no path on more than three vertices has perfect state transfer \cite{PhysRevLett.92.187902}.  This leads to the notion of pretty good state transfer meaning that the fidelity $\left\vert U_x(t)_{a,b}\right\vert$ can get arbitrarily close to one \cite{GODSIL2012129, VinetZhedanov2012}.
In \cite{Kempton2017}, Kempton et al. showed that adding a loop with transcendental weight $\alpha$ to each end of a path would generate pretty good state transfer between the two end-vertices.  

\begin{figure}
\centering
\begin{tikzpicture}[scale=0.6, every node/.style={circle, fill=black, inner sep=1.8pt}]

	%\clip (-6.5, -1.4) rectangle (10.5, 6.2);

    \pgfmathsetmacro{\px}{2};
    \pgfmathsetmacro{\py}{6};
    \pgfmathsetmacro{\pu}{1.5};

    \draw[thick,blue] (\px,\py) node[fill=blue] {} -- (\px+\pu,\py)  node[fill=blue] {} -- (\px+1.5*\pu,\py);
    \node[fill=none, blue] at (\px + 2 *\pu,\py) {$\dots$};
    \draw[thick,blue] (\px+2.5*\pu,\py) -- (\px+3*\pu,\py) node[fill=blue] {} -- (\px+4*\pu,\py) node[fill=blue] {};
    \node[fill=blue] (endp) at (\px+4*\pu, \py) {};
	\draw[blue] (endp) to[out=120, in=60, looseness=20] node[right, fill = none] {$\alpha$} (endp);

    \node[fill = none] at (\px-1.5*\pu, \py) {\bl{Branch $\widehat{P}_n$}};
    %%%%%%%%
	
	\pgfmathsetmacro{\ax}{11};
	\pgfmathsetmacro{\ay}{5};
    \pgfmathsetmacro{\bx}{11};
    \pgfmathsetmacro{\by}{6.5};

    \node(a) at (\ax,\ay) {};
	\node(b) at (\bx,\by) {};
	
	\draw[thick] (a) -- (b);
	
	\node[fill = none] at (\bx+1.5*\pu, \ay-0.75*\pu) {$K_2 \circ \bl{\widehat{P}_n}$};
	
	\draw[thick,blue] (\ax,\ay) node {} -- (\ax+\pu,\ay)  node[fill=blue] {} -- (\ax+1.5*\pu,\ay);
    \node[fill=none, blue] at (\ax + 2 *\pu,\ay) {$\dots$};
    \draw[thick,blue] (\ax+2.5*\pu,\ay) -- (\ax+3*\pu,\ay) node[fill=blue] {} -- (\ax+4*\pu,\ay) node[fill=blue] {};
    \node[fill=blue] (enda) at (\ax+4*\pu, \ay) {};
	\draw[blue] (enda) to[out=120, in=60, looseness=20] node[right, fill = none] {$\alpha$} (enda);
    
    \draw[thick,blue] (\bx,\by) node {} -- (\bx+\pu,\by)  node[fill=blue] {} -- (\bx+1.5*\pu,\by);
    \node[fill=none, blue] at (\bx + 2 *\pu,\by) {$\dots$};
    \draw[thick,blue] (\bx+2.5*\pu,\by) -- (\bx+3*\pu,\by) node[fill=blue] {} -- (\bx+4*\pu,\by) node[fill=blue] {};

     \node[fill=blue] (endb) at (\bx+4*\pu, \by) {};
	\draw[blue] (endb) to[out=120, in=60, looseness=20] node[right, fill = none] {$\alpha$} (endb);

    %%%%%%%%
    \pgfmathsetmacro{\bax}{1};
	\pgfmathsetmacro{\bay}{-2};
    \pgfmathsetmacro{\bbx}{2};
    \pgfmathsetmacro{\bby}{0};
    \pgfmathsetmacro{\bcx}{1};
    \pgfmathsetmacro{\bcy}{1.5};

	\node (b1) at (\bax, \bay) {};
	\node (b2) at (\bbx, \bby) {};
	\node (b3) at (\bcx, \bcy) {};
	
	\node[fill = none] at (\bax+1.5*\pu, \bay-\pu) {$\vec{K_3} \circ \bl{\widehat{P}_n}$};
	
	\draw[thick, -{Stealth[length=3mm]}] (b1) -- (b2);
	\draw[thick, -{Stealth[length=3mm]}] (b2) -- (b3);
	\draw[thick, -{Stealth[length=3mm]}] (b3) -- (b1);

    \draw[thick, blue] (\bax, \bay) node {} -- (\bax+\pu, \bay) node[fill=blue] {} -- (\bax+1.5*\pu, \bay);
    \node[fill=none] at (\bax+2*\pu,\bay) {$\dots$};
    \draw[thick, blue] (\bax+2.5*\pu, \bay) -- (\bax+3*\pu,\bay) node[fill=blue] {} -- (\bax+4*\pu, \bay);
    \node[fill=blue] (end1) at (\bax+4*\pu, \bay) {};
	\draw[blue] (end1) to[out=120, in=60, looseness=20] node[right, fill = none] {$\alpha$} (end1);

	  \draw[thick, blue] (\bbx, \bby) node {} -- (\bbx+\pu, \bby) node[fill=blue] {} -- (\bbx+1.5*\pu, \bby);
    \node[fill=none] at (\bbx+2*\pu,\bby) {$\dots$};
    \draw[thick, blue] (\bbx+2.5*\pu, \bby) -- (\bbx+3*\pu,\bby) node[fill=blue] {} -- (\bbx+4*\pu, \bby);
    \node[fill=blue] (end2) at (\bbx+4*\pu, \bby) {};
	\draw[blue] (end2) to[out=120, in=60, looseness=20] node[right, fill = none] {$\alpha$} (end2);

    \draw[thick, blue] (\bcx, \bcy) node {} -- (\bcx+\pu, \bcy) node[fill=blue] {} -- (\bcx+1.5*\pu, \bcy);
    \node[fill=none] at (\bcx+2*\pu,\bcy) {$\dots$};
    \draw[thick, blue] (\bcx+2.5*\pu, \bcy) -- (\bcx+3*\pu,\bcy) node[fill=blue] {} -- (\bcx+4*\pu, \bcy);
    \node[fill=blue] (end3) at (\bcx+4*\pu, \bcy) {};
	\draw[blue] (end3) to[out=120, in=60, looseness=20] node[right, fill = none] {$\alpha$} (end3);

%%%%%%%%
    \pgfmathsetmacro{\bax}{11};
	\pgfmathsetmacro{\bay}{-2};
    \pgfmathsetmacro{\bbx}{12};
    \pgfmathsetmacro{\bby}{0};
    \pgfmathsetmacro{\bcx}{11};
    \pgfmathsetmacro{\bcy}{1.5};

	\node (b1) at (\bax, \bay) {};
	\node (b2) at (\bbx, \bby) {};
	\node (b3) at (\bcx, \bcy) {};
	
	\node[fill = none] at (\bax+1.5*\pu, \bay-\pu) {$(\alpha \vec{K_3})\circ \bl{P_n}$};
	
	\draw[thick, -{Stealth[length=3mm]}] (b1) -- (b2) node[fill=none, midway, right] {$\alpha$};
	\draw[thick, -{Stealth[length=3mm]}] (b2) -- (b3) node[fill=none, midway, right] {$\alpha$};
	\draw[thick, -{Stealth[length=3mm]}] (b3) -- (b1) node[fill=none, midway, left] {$\alpha$};

    \draw[thick, blue] (\bax, \bay) node {} -- (\bax+\pu, \bay) node[fill=blue] {} -- (\bax+1.5*\pu, \bay);
    \node[fill=none] at (\bax+2*\pu,\bay) {$\dots$};
    \draw[thick, blue] (\bax+2.5*\pu, \bay) -- (\bax+3*\pu,\bay) node[fill=blue] {} -- (\bax+4*\pu, \bay)node[fill=blue] {};
    
	  \draw[thick, blue] (\bbx, \bby) node {} -- (\bbx+\pu, \bby) node[fill=blue] {} -- (\bbx+1.5*\pu, \bby);
    \node[fill=none] at (\bbx+2*\pu,\bby) {$\dots$};
    \draw[thick, blue] (\bbx+2.5*\pu, \bby) -- (\bbx+3*\pu,\bby) node[fill=blue] {} -- (\bbx+4*\pu, \bby)node[fill=blue] {};
      
    \draw[thick, blue] (\bcx, \bcy) node {} -- (\bcx+\pu, \bcy) node[fill=blue] {} -- (\bcx+1.5*\pu, \bcy);
    \node[fill=none] at (\bcx+2*\pu,\bcy) {$\dots$};
    \draw[thick, blue] (\bcx+2.5*\pu, \bcy) -- (\bcx+3*\pu,\bcy) node[fill=blue] {} -- (\bcx+4*\pu, \bcy)node[fill=blue] {};

\end{tikzpicture}
\caption{The transference principle for quantum state transfer applies to the above rooted products when $\alpha$ is transcendental.}
\label{fig:intro_example}
\end{figure}
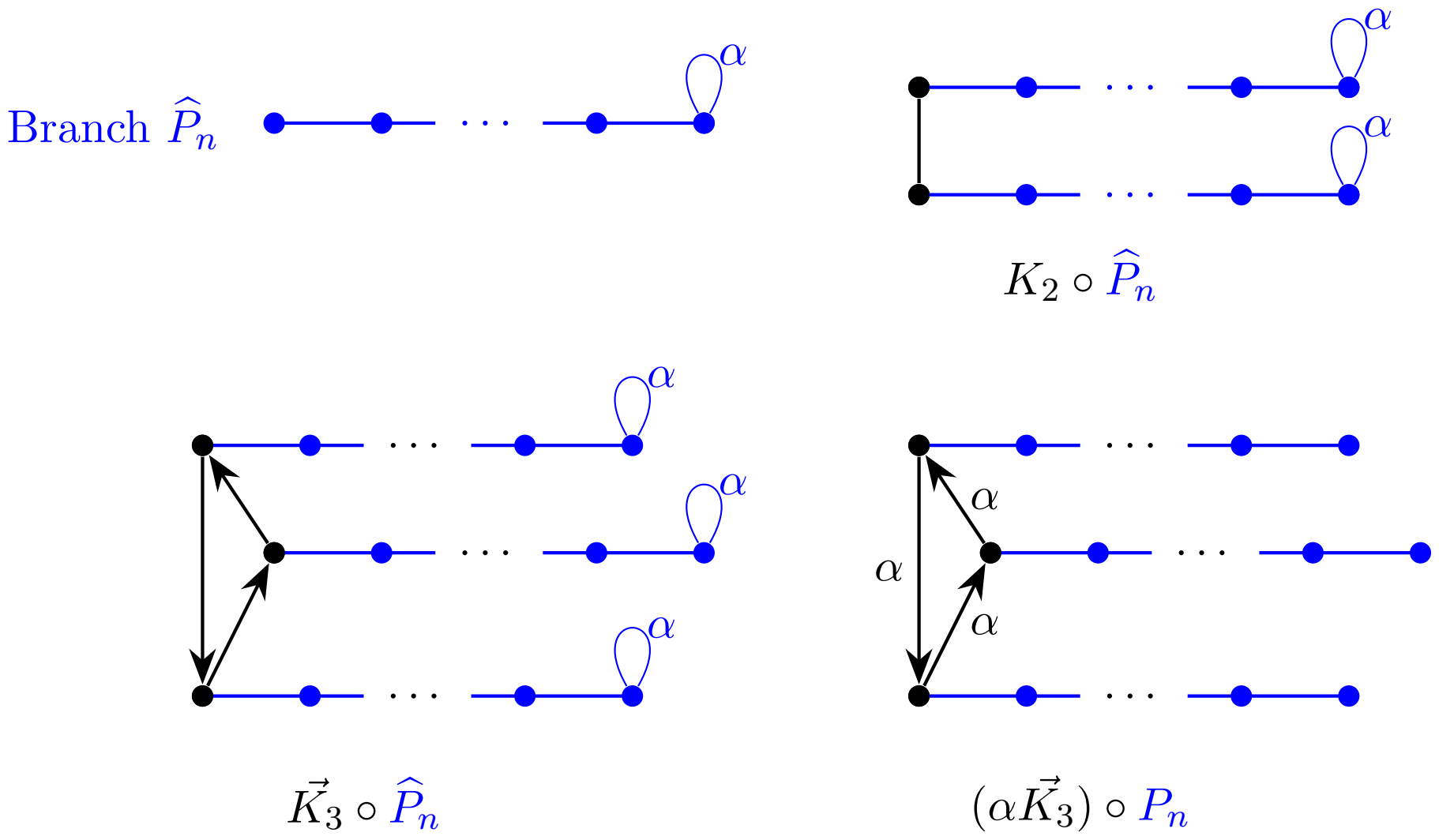

Given a graph $X$ with $m$ vertices and a graph $Y$ with a root, the {\em rooted product of $X$ and $Y$}, denoted by $\rt{X}{Y}$, is the graph
obtained by taking $m$ copies of $Y$ and identifying each vertex in $X$ with the root of an individual copy of $Y$ \cite{godsil1978new}.
We call $X$ the {\em base} and $Y$ the {\em branch} of the rooted product.
For example, if a looped path considered in \cite{Kempton2017} has length $2n$, then it is
the rooted product $\rt{K_2}{\widehat{P}_n}$, where $\widehat{P}_n$ is the looped path given in Figure~\ref{fig:intro_example}.
In \cite{acuaviva_chiral}, Acuaviva \etal showed that there is pretty good state transfer between any two looped vertices in $\rt{\vec{K_3}}{\widehat{P}_n}$ if $\alpha$ is transcendental.   In both examples, perfect state transfer occurs between any two vertices in the base, and pretty good state transfer occurs between any two looped end-vertices of the branches.  Note that the looped vertices are at large distance from each other.  Following \cite{tinopaper}, we say that these rooted products satisfy the transference principle for quantum state transfer.  

Given a graph $X$, we use $\alpha X$ to denote the graph with adjacency matrix $\alpha \adj{X}$.
In \cite{tinopaper}, Tamon, Tucker and the first author showed that if $Y$ is controllable at its root, then there exist infinitely many real numbers $\alpha$
for which the transference principle for state transfer holds in the rooted product $\rt{(\alpha X)}{Y}$.

In this paper, we expand the above results to the generalized Cartesian product of graphs $\gc{(\X{1},\ldots, \X{n})}{Y}$, which can be viewed as the rooted product with
multiple base graphs and a branch graph $Y$.  
In Section~\ref{Section:Product}, we give the necessary background on the generalized Cartesian product, including
the description of a natural partition the vertex set of a generalized Cartesian product into the so-called {\em layers}.  

In Section~\ref{Section:SufficientConditions}, we give sufficient conditions on 
the base graphs and the branch graph so that any instance of the quantum walk on the base graphs can be approximated in any layer of the generalized Cartesian product.   This result shows that the transference principle is not limited to state transfer.  Other desirable behaviors, such as fractional revival and uniform mixing, can be transferred to a layer whose vertices are at large distances from each other.

In Section~\ref{Section:Single}, we extend the result in \cite{tinopaper} to transference of any instance of the quantum walk on the (single) base in a rooted product.  We give an infinite family of graphs that  achieve the transference property without requiring edge weights.

In Section~\ref{Section:Multiple}, we allow multiple base graphs but focus on using paths as the branches.
We give a construction where layer-wise $\epsilon$-uniform mixing, pairwise pretty good state transfer and pairwise pretty good fractional revival occur within each layer of the generalized Cartesian product.  

Please see \cite{CGBook} for the background on continuous-time quantum walks, pretty good state transfer and $\epsilon$-uniform mixing, and see \cite{PGFR} for pretty good fractional revival.

%%%%%%%%%%%%%%%%%%%%%%%%%%%%%%%%%%%%%%%%%%%%%%%%%%%%%%%%%%%%%%%%%%%%%%%%
%%%%%%%%%%%%%%%%%%%%%%%%%%%%%%%%%%%%%%%%%%%%%%%%%%%%%%%%%%%%%%%%%%%%%%%%
\section{Generalized Cartesian product}
\label{Section:Product}

We start by introducing the notations used throughout this paper. 
For a graph $X$, we denote the spectrum of $\adj{X}$ by $\Sp(X)$ and the characteristic polynomial of $\adj{X}$ by
$\phi(X,t)$.  We use $e_s$ to stand for the characteristic vector of the vertex $s$ in $V_X$. 

We now introduce the generalized Cartesian product which was first defined by Borowiecki and Szelecka in \cite{GeneralizedCartesian}.

\begin{definition}
Let $\cX=\left(\X{1},\ldots, \X{n}\right)$ where $\X{1}, \ldots, \X{n}$ are graphs on the vertex set $V_X$.   Let $Y$ be a graph on the vertex set $V_Y=\{1,\ldots,n\}$.
The {\em generalized Cartesian product $\gc{\cX}{Y}$} is a graph with vertex set $V_X \times V_Y$.   The vertices $(a,r)$ and $(b,s)$ are adjacent if one of the following holds:
\begin{enumerate}[i.]
\item $r=s$ and $a$ is adjacent to $b$ in $\X{s}$, 
\item $a=b$ and $r$ is adjacent to $s$ in $Y$.
\end{enumerate}
We call the non-empty graphs in $\cX$ the base graphs and $Y$ the branch of $\gc{\cX}{Y}$.
%For $y\in V_Y$,  we call the set $\left\{(a,y) : a\in V_X \right\}$ the {\em $y$-th layer of $\gc{\cX}{Y}$}.
\end{definition}

\begin{figure}[H]
\centering
\begin{tikzpicture}[scale=0.7, every node/.style={circle, fill=black, inner sep=1.8pt}]

\pgfmathsetmacro{\w}{2};
\pgfmathsetmacro{\h}{1};
\pgfmathsetmacro{\ax}{0};
\pgfmathsetmacro{\ay}{4*\h};
\pgfmathsetmacro{\bx}{0};
\pgfmathsetmacro{\by}{3*\h};
\pgfmathsetmacro{\cx}{0};
\pgfmathsetmacro{\cy}{2*\h};
\pgfmathsetmacro{\dx}{0};
\pgfmathsetmacro{\dy}{\h};

\node (a1) at (\ax, \ay) {};
\node (a5) at (\ax+4*\w, \ay) {};
\node (b1) at (\bx, \by) {};
\node (b5) at (\bx+4*\w, \by) {};
\node (c1) at (\cx, \cy) {};
\node (c5) at (\cx+4*\w, \cy) {};
\node (d1) at (\dx, \dy) {};
\node (d5) at (\dx+4*\w, \dy) {};

\draw[thick, blue] (\ax, \ay) node {} -- (\ax+\w, \ay) node[fill=blue] {} -- (\ax+2*\w, \ay) node[fill=blue] {} -- (\ax+3*\w, \ay) node[fill=blue] {} -- (\ax+4*\w, \ay) node{};
\draw[thick, blue] (\bx, \by) node {} -- (\bx+\w, \by) node[fill=blue] {} -- (\bx+2*\w, \by) node[fill=blue] {} -- (\bx+3*\w, \by) node[fill=blue] {} -- (\bx+4*\w, \by) node{};
\draw[thick, blue] (\cx, \cy) node {} -- (\cx+\w, \cy) node[fill=blue] {} -- (\cx+2*\w, \cy) node[fill=blue] {} -- (\cx+3*\w, \cy) node[fill=blue] {} -- (\cx+4*\w, \cy) node{};
\draw[thick, blue] (\dx, \dy) node {} -- (\dx+\w, \dy) node[fill=blue] {} -- (\dx+2*\w, \dy) node[fill=blue] {} -- (\dx+3*\w, \dy) node[fill=blue] {} -- (\dx+4*\w, \dy) node{};

\draw [thick] (a1)--(b1);
\draw [bend right=25] (a1)to(c1);
\draw [thick, bend right=40] (a1)to(d1);
\draw [thick] (b1)--(c1);
\draw [thick, bend right=25] (b1)to(d1);
\draw [thick] (c1)--(d1);

\draw [thick] (a5)--(b5);
\draw [thick] (b5)--(c5);
\draw [thick] (c5)--(d5);
\draw [thick, bend left=40] (a5)to(d5);

\draw [dotted] (\ax,2.5*\h) ellipse (0.75cm and 2cm);
\draw [dotted] (\ax+\w,2.5*\h) ellipse (0.75cm and 2cm);
\draw [dotted] (\ax+2*\w,2.5*\h) ellipse (0.75cm and 2cm);
\draw [dotted] (\ax+3*\w,2.5*\h) ellipse (0.75cm and 2cm);
\draw [dotted] (\ax+4*\w,2.5*\h) ellipse (0.75cm and 2cm);
\end{tikzpicture}
\caption{The generalized Cartesian product $\gc{\left(K_4, \overline{K}_4, \overline{K}_4,\overline{K}_4,C_4\right)}{P_5}$} with five layers, two base graphs $K_4$ and $C_4$, and the branch graph $P_5$.
\label{figure:GenCartEx}
\end{figure}

When $\X{s}=X$ for all $s$, $\gc{\cX}{Y}$ is the Cartesian product of $X$ and $Y$. 
On the other hand, if $\X{r}$ is the only non-empty graph then
$\gc{\cX}{Y}$  is the rooted product of a single base $\X{r}$ with the branch $Y$ having $r$ as its root.  We view $\gc{\cX}{Y}$ as a generalization of $\rt{X}{Y}$ that has multiple bases.

The adjacency matrix of $\gc{\cX}{Y}$ can be written as
\begin{equation}\label{Eqn:AdjGC}
\adj{\gc{\cX}{Y}} = I_{\vert V_X\vert} \otimes \adj{Y} + \sum_{s=1}^n \adj{\X{s}} \otimes e_se_s^T.
\end{equation}
We now show that if the adjacency matrices of the graphs in $\cX$ pairwise commute, then each eigenprojection of 
$\adj{\gc{\cX}{Y}}$ can be written as the Kronecker product of two projection matrices.
It is this nice structure of the eigenprojections that enables the approximation result given in Section~\ref{Section:SufficientConditions}.

Suppose $\adj{\X{1}}, \ldots, \adj{\X{n}}$ are simultaneously diagonalizable with common
eigenprojections $E_1,\ldots, E_h$.
For $s=1,\ldots, n$ and $i=1,\ldots,h$, we use $\la{i}{s}$ to denote the eigenvalue of $\adj{\X{s}}$ satisfying
\begin{equation}
\label{Eqn:EigenvalueXs}
    \adj{\X{s}} E_i = \la{i}{s} E_i.
\end{equation}
We further assume that $\left(\la{i}{1},\ldots,\la{i}{n}\right)\neq \left(\la{j}{1},\ldots,\la{j}{n}\right)$, for $i\neq j$.
For $i=1,\ldots,h$, let $Y_i$ be the graph obtained from adding a loop with weight $\la{i}{s}$
to vertex $s$ in $Y$, for $s\in V_Y$. 
(If $\X{s}$ is the empty graph then $\la{i}{s}=0$ for all $i$ and we omit the loop 
at vertex $s$ in $Y_i$.)
The adjacency matrix of $Y_i$ is
\begin{equation}
\label{Eqn:AdjY_i}
\adj{Y_i} = \adj{Y} + \sum_{s=1}^n \la{i}{s} e_se_s^T.
\end{equation}

\begin{example}
\label{Eg:GenCart}
For $\gc{\left(K_4, \overline{K}_4, \overline{K}_4,\overline{K}_4,C_4\right)}{P_5}$, as shown in Figure~\ref{figure:GenCartEx}, the adjacency matrices of $K_4$, $\overline{K}_4$ and $C_4$ pairwise commute, and
we have
%\begin{figure}[H]
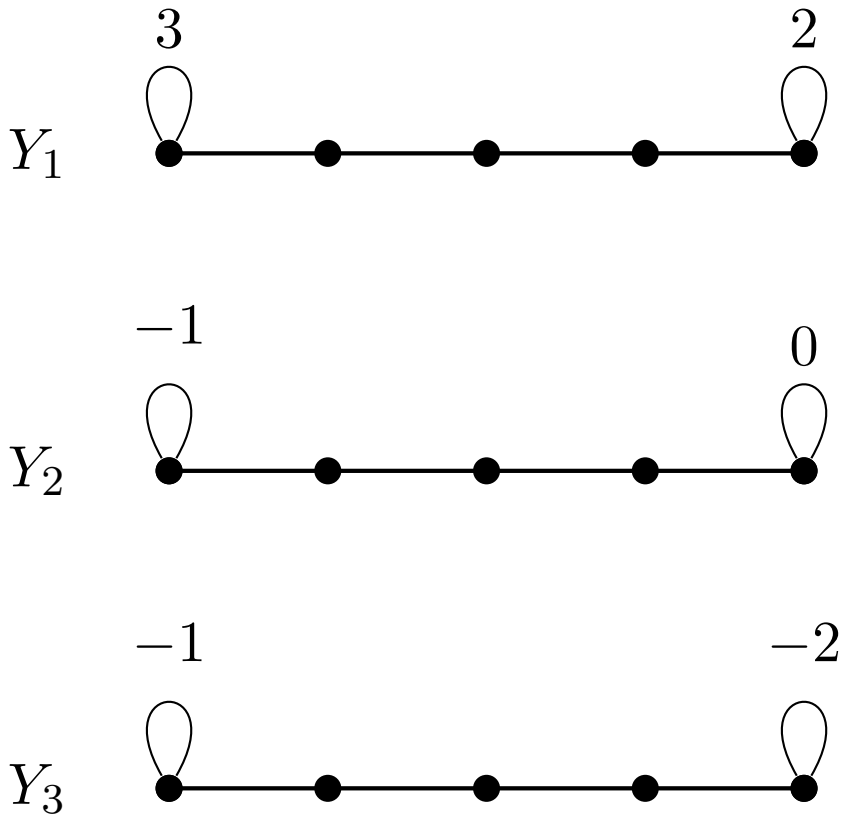
\begin{center}
\begin{tikzpicture}[scale=0.7, every node/.style={circle, fill=black, inner sep=1.8pt}]

\pgfmathsetmacro{\w}{1.5};
\pgfmathsetmacro{\h}{3};
\pgfmathsetmacro{\ax}{0};
\pgfmathsetmacro{\ay}{0+2*\h};
\pgfmathsetmacro{\bx}{0};
\pgfmathsetmacro{\by}{0+\h};
\pgfmathsetmacro{\cx}{0};
\pgfmathsetmacro{\cy}{0};

\node (a1) at (\ax, \ay) {};
\node (b1) at (\bx, \by) {};
\node (c1) at (\cx, \cy) {};
\node (a5) at (\ax+4*\w, \ay) {};
\node (b5) at (\bx+4*\w, \by) {};
\node (c5) at (\cx+4*\w, \cy) {};

\draw (\ax+5.5*\w,\ay) coordinate[label=right:{$E_1 = \frac{1}{4}\bmat{1&1&1&1\\1&1&1&1\\1&1&1&1\\1&1&1&1}$}];
\draw (\ax-0.5*\w,\ay) coordinate[label=left:{$Y_1$}];
\draw[thick] (\ax, \ay) node {} -- (\ax+\w, \ay) node {} -- (\ax+2*\w, \ay) node {} -- (\ax+3*\w, \ay) node {} -- (\ax+4*\w, \ay) node{};
\draw (a1) to[out=120, in=60, looseness=20] node[above, fill = none] {$3$} (a1);
\draw (a5) to[out=120, in=60, looseness=20] node[above, fill = none] {$2$} (a5);

\draw (\bx+5.5*\w,\by) coordinate[label=right:{$E_2 = \frac{1}{2}\bmat{1&0&-1&0\\0&1&0&-1\\-1&0&1&0\\0&-1&0&1}$}];
\draw (\bx-0.5*\w,\by) coordinate[label=left:{$Y_2$}];
\draw[thick] (\bx, \by) node {} -- (\bx+\w, \by) node {} -- (\bx+2*\w, \by) node {} -- (\bx+3*\w, \by) node {} -- (\bx+4*\w, \by) node{};
\draw (b1) to[out=120, in=60, looseness=20] node[above, fill = none] {$-1$} (b1);
\draw (b5) to[out=120, in=60, looseness=20] node[above, fill = none] {$0$} (b5);

\draw (\cx+5.5*\w,\cy) coordinate[label=right:{$E_3 = \frac{1}{4}\bmat{1&-1&1&-1\\-1&1&-1&1\\1&-1&1&-1\\-1&1&-1&1}$}];
\draw (\cx-0.5*\w,\cy) coordinate[label=left:{$Y_3$}];
\draw[thick] (\cx, \cy) node {} -- (\cx+\w, \cy) node {} -- (\cx+2*\w, \cy) node {} -- (\cx+3*\w, \cy) node {} -- (\cx+4*\w, \cy) node{};
\draw (c1) to[out=120, in=60, looseness=20] node[above, fill = none] {$-1$} (c1);
\draw (c5) to[out=120, in=60, looseness=20] node[above, fill = none] {$-2$} (c5);

\end{tikzpicture}
\end{center}
    
\end{example}

Using the above notations, we now give the spectral decomposition of $\adj{\gc{\cX}{Y}}$.
\begin{lemma}\label{Lem:SpecDecomp}
Suppose the adjacency matrices of the graphs in $\cX=\left(\X{1},\ldots,\X{n}\right)$ pairwise commute
with common eigenprojections $E_1, \ldots, E_h$.
For $i=1,\ldots,h$, let $Y_i$ be the graph with adjacency matrix given in Equation~(\ref{Eqn:AdjY_i}) and let $\theta_{ij}$ be an eigenvalue of $\adj{Y_i}$ with corresponding eigenprojection $F_{ij}$.
Then
\begin{equation*}
    \adj{\gc{\cX}{Y}} = \sum_{i=1}^h \  \sum_{\theta_{ij}\in \Sp(Y_i)} \theta_{ij}E_i \otimes F_{ij}.
\end{equation*}
\end{lemma}
\begin{proof}
It follows from Equations~(\ref{Eqn:AdjGC}) and (\ref{Eqn:EigenvalueXs}) that
\begin{eqnarray*}
\adj{\gc{\cX}{Y}} \left(E_i \otimes F_{ij} \right)
&=& E_i \otimes \adj{Y}F_{ij} + \sum_{s=1}^n \left(\la{i}{s}E_i\right)\otimes \left(e_se_s^T F_{ij}\right)\\
&=& E_i \otimes \left(\adj{Y_i} F_{ij}\right)\\
&=& \theta_{ij} \left(E_i\otimes F_{ij}\right).
\end{eqnarray*}
\end{proof}
Note that $ \Sp(\gc{\cX}{Y}) = \displaystyle \bigcup_{i=1}^h \Sp(Y_i)$ and 
$\displaystyle \phi\left(\gc{\cX}{Y}\right) = \prod_{i=1}^h \phi(Y_i,t)$.

%%%%%%%%%%%%%%%%%%%%%%%%%%%%%%%%%%%%%%%%%%%%%%%%%%%%%%%%%%%%%%%%%%%%%%%%
%%%%%%%%%%%%%%%%%%%%%%%%%%%%%%%%%%%%%%%%%%%%%%%%%%%%%%%%%%%%%%%%%%%%%%%%
\section{Layer-wise approximation}
\label{Section:SufficientConditions}

The structure of the generalized Cartesian product gives a natural partition of its vertex set, as illustrated in Figure~\ref{figure:GenCartEx}. 
The $y^{\textrm{th}}$ cell in this partition is associated with the graph $\X{y}$ and the vertex $y\in V_Y$ .
We call this cell the {\em $y^{\textrm{th}}$ layer} of $\gc{\cX}{Y}$.  Note that the $y^{\textrm{th}}$ layer has
vertices $\left\{(a,y) : a\in V_X\right\}$, and it has a corresponding principal submatrix of $U_{\gc{\cX}{Y}}(t)$.

In this section, we present sufficient conditions on $\cX$ and $Y$ so that, for any $B \in \Spn_{\R} \left\{\adj{\X{1}},\ldots, \adj{\X{n}} \right\}$ and $\tau \in \R$, the matrix $e^{\ii \tau B}$ can be approximated by the principal submatrix
of $U_{\gc{\cX}{Y}}(t)$ corresponding to any layer.
Kronecker's Theorem \cite[Chapter 3]{levitan1982almost} and field trace are two standard tools used in this type of approximation.

\begin{theorem}[Kronecker's Theorem]
\label{Thm:Kronecker}
    Let $\theta_1,\ldots, \theta_k,\ \zeta_1,\ldots,\zeta_k \in \R$.  For $\epsilon >0$, 
    the system of inequalities
    \begin{equation*}
        \left\vert \theta_j t - \zeta_j \right\vert < \epsilon \pmod{2\pi}, \quad \text{for $j=1,\ldots,k$,}
    \end{equation*}
    has a solution $t\in \R$
     if and only if, for any integers $l_1,\ldots, l_k$,
     \begin{equation*}
         l_1\theta_1+\cdots +l_k\theta_k=0
     \end{equation*} 
     implies
     \begin{equation*}
         l_1\zeta_1+\cdots +l_k\zeta_k\equiv 0 \pmod{2\pi}.
     \end{equation*}
\end{theorem}

Let $L$ be a finite extension of a field $F$.  Then $L$ is a vector space over $F$ of dimension $[L:F]$.
For $\theta\in L$, let $\hat{\theta}:L\rightarrow L$ be the $F$-linear map defined by $\hat{\theta}(\xi) = \theta \xi$, for $\xi \in L$.  The field trace of $\theta$ is
\begin{equation*}
    \Tr_{L/F}(\theta) = \Tr(\hat{\theta}).
\end{equation*}
\begin{lemma}\cite[Theorem 8.1.2]{Roman2006}
\label{Lem:FieldTrace}
    If the minimal polynomial of $\theta$ over $F$ is $t^n+a_{n-1}t^{n-1}+\ldots+a_0$ then
\begin{equation*}
    \Tr_{L/F}(\theta) = \frac{-[L:F]}{n}a_{n-1}.
\end{equation*}
\end{lemma}

Let $F$ be the smallest extension field of $\Q$ that contains all the entries of $\adj{Y}$ and $\bigcup_{s=1}^n \Sp\left(\X{s}\right)$.  Let $L$ be the splitting field of $\phi\left(\gc{\cX}{Y},t\right)$ over $F$.

\begin{theorem}\label{Thm:Approximation}
Suppose the adjacency matrices of the graphs in  
\begin{equation*}
    \cX=\left(\X{1},\ldots,\X{n}\right)
\end{equation*}
pairwise commute, and $\gc{\cX}{Y}$ satisfies the following conditions:
\begin{enumerate}[(a)]
\item 
\label{Conda}
For $i=1,\ldots, h$, $\phi(Y_i,t)$ is irreducible over $F$.
\item
\label{Condb}
For $s=1,\ldots,n$, 
\begin{equation*}
    \Spn_{\Q} \Sp\left(\X{s}\right) \ \bigcap\ \Spn_{\Q}\left( \bigcup_{w\neq s} \Sp\left(\X{w}\right)\right) = \{0\}
\end{equation*}
and 
\begin{equation*}
    \Spn_{\Q} \left\{\Tr \left(\adj{Y}\right)\right\} \ \bigcap \ \Spn_{\Q}\left( \bigcup_{w=1}^n \Sp\left(\X{w}\right)\right) = \{0\}.
\end{equation*}
\end{enumerate}
Given any $B \in \Spn_{\R} \left\{\adj{\X{1}},\ldots, \adj{\X{n}}\right\}$, for any  $\tau\in \R$ and $\epsilon > 0$, there exists $t\in \R$ such that
for any for $a, b \in V_X$ and $y\in V_Y$, we have
\begin{equation*}
    \left\vert U_{\gc{\cX}{Y}}(t)_{(a,y),(b,y)} -  U_B(t)_{a,b}\right\vert < \epsilon.
\end{equation*}

\end{theorem}
\begin{proof}
Let $B = \sum_{s=1}^n c_s \adj{\X{s}}$.   Using the notations from Section~\ref{Section:Product}, the eigenvalues of $B$ are $\beta_i = \sum_{s=1}^n c_s \la{i}{s}$, for $i=1,\ldots,h$. 
We first use Kronecker's Theorem to show that 
\ignore{
\begin{eqnarray}
\label{Eqn:Kronecker}
\forall \ \epsilon_1>0, && \exists \ t \in \R  \text{ such that } 
    \left\vert \theta_{ij}t - \beta_i\tau\right\vert < \epsilon_1 \pmod{2\pi} , \\
 &&\text{ for $1 \leq i\leq h$ and $\theta_{ij} \in \Sp(Y_i)$.} \nonumber
\end{eqnarray}
}
\begin{equation}
\label{Eqn:Kronecker} 
\forall \ \epsilon_1>0,\ \exists \ t \in \R \text{ s.t. }
\left\vert \theta_{ij}t - \beta_i\tau\right\vert < \epsilon_1 \ (\textrm{mod}\ 2\pi) \text{ for all $i$ and $\theta_{ij}$.}
\end{equation}

By Condition~(\ref{Conda}), $\phi(Y_i,t)$ is the minimal polynomial of $\theta_{ij}$ over $F$, for all $j$.
Note that $\phi(Y_i,t)$ has degree $n$ and the coefficient of $t^{n-1}$ in $\phi(Y_i,t)$ is
\begin{equation*}
    -\Tr\left(\adj{Y_i}\right) = -\left( \Tr\left(\adj{Y}\right) + \sum_{s=1}^n \la{i}{s}\right).
\end{equation*}
Hence 
\begin{equation*}
    \Tr_{L/F} (\theta_{ij}) = \frac{[L:F]}{n} \left( \Tr\left(\adj{Y}\right) + \sum_{s=1}^n \la{i}{s}\right).
\end{equation*}
Suppose there are integers $l_{ij}$'s satisfying
\begin{equation*}
    \sum_{i=i}^h \sum_{j=1}^{\vert \Sp(Y_i)\vert} l_{ij}\theta_{ij}=0.
\end{equation*}
Applying the field trace gives
\begin{equation*}
\left( \sum_{i=1}^h \sum_{j=1}^{\vert \Sp(Y_i)\vert} l_{ij} \right) \Tr\left(\adj{Y}\right) + 
\sum_{s=1}^n \sum_{i=1}^h \sum_{j=1}^{\vert \Sp(Y_i)\vert} l_{ij} \la{i}{s} = 0.
\end{equation*}
It follows from Condition~(\ref{Condb}) that
\begin{equation*}
    \sum_{i=1}^h \sum_{j=1}^{\vert \Sp(Y_i)\vert} l_{ij} \la{i}{s} = 0, \quad \text{for each $s$}
\end{equation*}
which implies
\begin{equation*}
    \sum_{i=1}^h \sum_{j=1}^{\vert \Sp(Y_i)\vert} l_{ij} \left(\beta_i \tau\right)
    =\tau \sum_{s=1}^n c_s \left(\sum_{i=1}^h \sum_{j=1}^{\vert \Sp(Y_i)\vert} l_{ij} \la{i}{s}\right)  =0,
\end{equation*}
and Statement~(\ref{Eqn:Kronecker}) follows from Theorem~\ref{Thm:Kronecker}.

By Lemma~\ref{Lem:SpecDecomp}, we have
\begin{equation*}
U_{\gc{\cX}{Y}}(t)_{(a,y),(b,y)} = 
\sum_{i=1}^h \sum_{j=1}^{\vert \Sp(Y_i)\vert} e^{\ii t \theta_{ij}} (E_i)_{a,b} (F_{ij})_{y,y}.
\end{equation*}
From the spectral decomposition $\adj{Y_i} = \sum_{j} \theta_{ij} F_{ij}$, we see that $\sum_{j} F_{ij}=I_n$ which gives the second inequality below:
\begin{equation*}
    U_B(\tau)_{a,b} = \sum_{i=1}^h e^{\ii \tau \beta_i}(E_i)_{a,b} 
    = \sum_{i=1}^h \sum_{j=1}^{\vert \Sp(Y_i)\vert} e^{\ii \tau \beta_i}(E_i)_{a,b} (F_{ij})_{y,y}.
\end{equation*}
Combining the above equations and applying the triangle inequality yield
\begin{eqnarray*}
    \left\vert U_{\gc{\cX}{Y}}(t)_{(a,y),(b,y)} - U_B(\tau)_{a,b}\right\vert
    &=& \left\vert \sum_{i=1}^h \sum_{j=1}^{\vert \Sp(Y_i)\vert} \left(e^{\ii t\theta_{ij}}-e^{\ii\tau\beta_i}\right) (E_i)_{a,b} (F_{ij})_{y,y} \right\vert\\
    &\leq & \sum_{i=1}^h \sum_{j=1}^{\vert \Sp(Y_i)\vert} \left\vert e^{\ii(t\theta_{ij}-\tau \beta_i)}- 1\right\vert \left\vert (E_i)_{a,b} \right\vert \left\vert (F_{ij})_{y,y}\right\vert\\
    &< & \sum_{i=1}^h \sum_{j=1}^{\vert \Sp(Y_i)\vert} \left\vert e^{\ii\epsilon_1}- 1\right\vert \left\vert (E_i)_{a,b} \right\vert \left\vert (F_{ij})_{y,y}\right\vert
\end{eqnarray*}
with the last inequality resulting from (\ref{Eqn:Kronecker}).
For all $i,j$, $E_{i}$ and $F_{ij}$ are eigenprojections, so for $a,b \in V_X$ and $y\in V_Y$, both 
$ \left\vert (E_i)_{a,b} \right\vert$ and $\left\vert (F_{ij})_{y,y}\right\vert$ are bounded above by $1$.
Hence
\begin{equation*}
    \left\vert U_{\gc{\cX}{Y}}(t)_{(a,y),(b,y)} - U_B(\tau)_{a,b}\right\vert <
    \sum_{i=1}^h \sum_{j=1}^{\vert \Sp(Y_i)\vert} \left\vert e^{\ii\epsilon_1}- 1\right\vert 
    \leq \vert V_X\vert \vert V_Y\vert \epsilon_1.
\end{equation*}
The theorem follows by setting $\epsilon_1 = \epsilon \left(\vert V_X\vert \vert V_Y\vert\right)^{-1}$.
\end{proof}

Suppose $\gc{\cX}{Y}$ satisfies the conditions in Theorem~\ref{Thm:Approximation}.
If pretty good state transfer occurs between $a$ and $b$ in one of graphs in $\cX$, then there is pretty good state transfer between their corresponding vertices in any layer of $\gc{\cX}{Y}$.  Note that the approximation happens in every layer at the same time.  This implies that pretty good state transfer
occurs from any pure state supported on the branch association with the vertex $a$ to the corresponding pure state on the branch associated with $b$.

\begin{corollary}\label{Cor:Approximation}
Suppose the adjacency matrices of the graphs in 
\begin{equation*}
    \cX=\left(\X{1},\ldots,\X{n}\right) 
\end{equation*}
pairwise commute, and $\gc{\cX}{Y}$ satisfies Conditions~(\ref{Conda}) and (\ref{Condb}) in Theorem~\ref{Thm:Approximation}.
Then for $B \in \Spn_{\R} \left\{\adj{\X{1}},\ldots, \adj{\X{n}}\right\}$, for any time $\tau\in \R$ and $\epsilon > 0$, there exists $t\in \R$ satisfying 
\begin{equation*}
    \left\Vert U_{\gc{\cX}{Y}}(t) - U_B(\tau)\otimes I_{\vert V_Y \vert}\right\Vert < \epsilon,
\end{equation*}
where $\Vert \cdot \Vert$ is the Frobenius norm.
\end{corollary}
\begin{proof}
This corollary follows from Theorem~\ref{Thm:Approximation} and the fact that all columns of $U_{\gc{\cX}{Y}}(t)$ and $U_B(\tau)$ have norm one.  
\end{proof}

%%%%%%%%%%%%%%%%%%%%%%%%%%%%%%%%%%%%%%%%%%%%%%%%%%%%%%%%%%%%%%%%%%%%%%%%
%%%%%%%%%%%%%%%%%%%%%%%%%%%%%%%%%%%%%%%%%%%%%%%%%%%%%%%%%%%%%%%%%%%%%%%%
\section{Approximating a single base}
\label{Section:Single}

A generalized Cartesian product $\gc{\cX}{Y}$ with exactly one non-empty graph in $\cX$, say $\X{r}$,
is the rooted product of $\X{r}$ and $Y$ with root $r$. 
We extend the following theorem to the transference of any instance of the quantum walk on the base graph.

\begin{theorem}\cite[Theorem 3]{tinopaper}\label{Thm:TinoThm3}
Suppose $\adj{X}$ is invertible and $Y$ is controllable at its root $r$.
   If $X$ has pretty good state transfer between vertices $a$ and $b$, then there are infinitely many real numbers $\alpha$ so that
   the rooted produce $\rt{(\alpha X)}{Y}$ has pretty good state transfer between $(a,y)$ and $(b,y)$, for 
   all $y\in V_Y$.
\end{theorem}

Given a graph $Y$ on $n$ vertices, and $r\in V_Y$.  By Lemma~2.1 of \cite{Godsil2012},
the graph
$Y$ is {\em controllable at $r$} if and only if $\phi(Y,t)$ and $\phi(Y\backslash r,t)$ are coprime.

Let $F_0$ be the smallest extension field of $\Q$ containing the entries of $Y$ and the eigenvalues of $X$.
Let $F=F_0(\alpha)$ so that $\Sp(\alpha X) \subset F$.  

\begin{lemma}\cite[Lemma 2]{tinopaper}\label{Lem:TinoLem2}
Let $Y$ be a graph controllable at its root $r$.  Let $\alpha \in \R$ be transcendental over $F_0$.
For each non-zero eigenvalue $\lambda$ of $\adj{\alpha X}$,
the characteristic polynomial of $A(Y) + \lambda e_r e_r^T$ is irreducible over $F$.
\end{lemma}

We are ready to extend Theorem~\ref{Thm:TinoThm3} to layer-wise approximation.
\begin{theorem}\label{Thm:RTapprox}
Suppose $\adj{X}$ is invertible and $Y$ is a loopless graph that is controllable at its root $r$. Let $\alpha\in \R$ be transcendental over $F_0$.
For any time $\tau \in \R$ and $\epsilon > 0$, there exists $t \in \R$ such that
\begin{equation*}
    \left\Vert U_{\rt{(\alpha X)}{Y}}(t) - U_{(\alpha X)}(\tau)\otimes I_{V_Y} \right\Vert < \epsilon.
\end{equation*}
\end{theorem}
\begin{proof}
Condition~(\ref{Conda}) of Theorem~\ref{Thm:Approximation} follows directly from Lemma~\ref{Lem:TinoLem2}.
Since the rooted product  has only one base and $\Tr(Y)=0$, $\rt{(\alpha X}{Y}$ satisfies Condition~(\ref{Condb}) of Theorem~\ref{Thm:Approximation}.  This theorem then follows from Corollary~\ref{Cor:Approximation}.
\end{proof}
Note that $U_{(\alpha X)}(\tau) = U_X(\alpha \tau)$, so approximating the walk on the weighted graph $(\alpha X)$ is equivalent to
approximating the walk on $X$.

The choice of a transcendental $\alpha$ guarantees the irreducibility of the characteristic polynomial of $A(Y) + \lambda e_r e_r^T$ over $F$.  By the Hilbert Irreducibility Theorem, there exist integer weights that achieve the irreducibility condition.  They are, however, not easy to determine.  We now give an infinite family of rooted products that realize the layer-wise approximation without using any weights nor the controllability condition.  We use Eisenstein's criterion \cite[Theorem 1.7.3]{Roman2006} in our construction.

\begin{lemma}[Eisenstein's criterion]\label{Lem:Eisenstein}
Let $f(x) = a_nx^n+\cdots+a_1 x + a_0 \in \Z[x]$. If there exists a prime $p$ satisfying $p \vert a_i$, for $i=0,\ldots,n-1$, $p\nmid a_n$ and $p^2\nmid a_0$, then $p(x)$ is irreducible over $\Q$. 
\end{lemma}

\begin{theorem}
Let $Y$ be a simple graph with root $r$ such that $\phi(Y,t)$ satisfies Eisenstein Criterion with prime $p$ and $\adj{Y\backslash r}$ is not invertible.
If $X$ is a simple graph satisfying $\Sp(X) \subset p\Z$, then $\rt{X}{Y}$ satisfies Conditions~(\ref{Conda}) and (\ref{Condb}) of Theorem~\ref{Thm:Approximation}.
\end{theorem}
\begin{proof}
Condition~(\ref{Condb}) follows immediately from $\Tr(\adj{Y})=0$ and the fact that there is only one base graph in a rooted product.

Let $\phi_{\lambda}(t)$ be the characteristic polynomial of $A(Y) + \lambda e_r e_r^T$.  We want to show that, for $\lambda \in \Sp(X)$, $\phi_{\lambda}(t)$ is irreducible over $F=\Q$.

By Laplace expansion, we have
\begin{equation*}
    \phi_{\lambda}(t) = \phi(Y,t)-\lambda \phi(Y\backslash r,t).
\end{equation*}
Since the degree of $\phi(Y\backslash r,t)$ is strictly less than the degree of $\phi_{\lambda}(t)$,
and $\phi(Y\backslash r,t)$ has zero constant term, $\phi_{\lambda}(t)$
and $\phi(Y,t)$ have the same leading term and constant term.  As $p \vert \lambda$, $\phi_{\lambda}(t)$ also satisfies Eisenstein Criterion with prime $p$, and is therefore irreducible of $\Q$. 
Condition~(\ref{Conda}) holds for each $\lambda \in \Sp(X)$.
\end{proof}

\begin{figure}[H]
\centering
\begin{tikzpicture}[scale=0.45, every node/.style={circle, fill=black, inner sep=1.8pt}]
%    \node (a) at (0,0) {};
%    \node (b) at (1.5,0) {};
%    \node (c) at (1.5,1.5) {};
%    \node (d) at (0,1.5) {};
%    \draw (a) -- (b) -- (c) -- (d) -- cycle;
%    \draw (a) -- (c);
%    \draw (b) -- (d);
	
	\node (a1) at (0, 0) {};
	\node (b1) at (2, 0) {};
	\node (c1) at (2, 2) {};
	\node (d1) at (4, 0) {};
	\node (e1) at (4, 2) {};
	\node[circle, fill=red, inner sep=1.8pt, label=below:$r$] (f1) at (6, 0) {};
	\node (g1) at (6, 2) {};
	\node[shape=rectangle, fill=none, inner sep=2pt] (label1) at (4, -2) {$G_0$};
	
	\draw (a1) -- (b1) -- (d1) -- (f1);
	\draw (b1) -- (c1) -- (e1) -- (g1);
	\draw (c1) -- (d1) -- (g1) -- (f1);
	\draw (d1) -- (e1);
	
	\node (a2) at (8, 0) {};
	\node (b2) at (10, 0) {};
	\node (c2) at (10, 2) {};
	\node (d2) at (12, 0) {};
	\node (e2) at (12, 2) {};
	\node (f2) at (14, 0) {};
	\node (g2) at (14, 2) {};
	\node[circle, fill=red, inner sep=1.8pt, label=below:$r$] (h2) at (16, 0) {};
	\node (i2) at (16, 2) {};
	\node[shape=rectangle, fill=none, inner sep=2pt] (label2) at (12, -2) {$G_1$};
	
	\draw (a2) -- (b2) -- (d2) -- (f2);
	\draw (b2) -- (c2) -- (e2) -- (g2);
	\draw (c2) -- (d2) -- (g2) -- (f2);
	\draw (d2) -- (e2);
	\draw (i2) -- (h2) -- (f2);
	
	\node (a3) at (18, 0) {};
	\node (b3) at (20, 0) {};
	\node (c3) at (20, 2) {};
	\node (d3) at (22, 0) {};
	\node (e3) at (22, 2) {};
	\node (f3) at (24, 0) {};
	\node (g3) at (24, 2) {};
	\node (h3) at (26, 0) {};
	\node (i3) at (26, 2) {};
	\node[circle, fill=red, inner sep=1.8pt, label=below:$r$] (j3) at (28, 0) {};
	\node (k3) at (28, 2) {};
	\node[shape=rectangle, fill=none, inner sep=2pt] (label3) at (24, -2) {$G_2$};
	
	\draw (a3) -- (b3) -- (d3) -- (f3);
	\draw (b3) -- (c3) -- (e3) -- (g3);
	\draw (c3) -- (d3) -- (g3) -- (f3);
	\draw (d3) -- (e3);
	\draw (i3) -- (h3) -- (f3);
	\draw (k3) -- (j3) -- (h3);

\end{tikzpicture}
\caption{First three graphs in the construction by Yu \etal in \cite{qian2021note}.}
\label{fig:eisenstein_graph}
\end{figure}
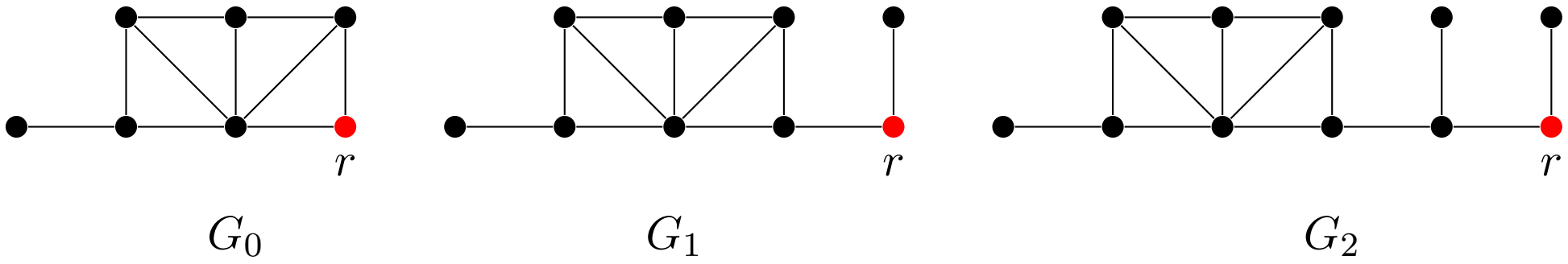

In \cite{qian2021note}, Yu \etal gave an inductive construction of a family of graphs whose characteristic polynomials satisfy Eisenstein Criterion with $p=2$.   The first three graphs of their construction are listed in Figure \ref{fig:eisenstein_graph} with the root labeled $r$.  For $l\geq 1$, $G_l \backslash r$ has an isolated vertex, so its adjacency matrix is not invertible.  
On the other hand, the $2m$-cube has spectrum $\{2j : -m\leq j\leq m\} \subset 2\Z$.  
When $X$ is a $2m$-cube and $Y$ is $G_l$, for some positive integers $m$ and $l$, the rooted product
$\rt{X}{Y}$ satisfies the conditions in Theorem~\ref{Thm:Approximation} and achieves layer-wise approximation.

%%%%%%%%%%%%%%%%%%%%%%%%%%%%%%%%%%%%%%%%%%%%%%%%%%%%%%%%%%%%%%%%%%%%%%%%
%%%%%%%%%%%%%%%%%%%%%%%%%%%%%%%%%%%%%%%%%%%%%%%%%%%%%%%%%%%%%%%%%%%%%%%%
\section{Approximating multiple bases}
\label{Section:Multiple}

In this section, we extend the layer-wise approximation to the generalized Cartesian products that have multiple base graphs.

%%%%%%%%%%%%%%%%%%%%%%%%%%%%%%%%%%%%%%%%%%%%%%%%%%%%%%%%%%%%%%%%%%%%%%%%
\subsection{Controllable branches}
\label{Subsection:Control}

%Let $Y=P_n$ be a path on $n$ vertices.
Let $\X{1},\ldots,\X{n}$ be graphs on the same vertex set, whose adjacency matrices
are simultaneously diagonalizable.  We define 
the $E_i$'s and $\lambda_i$'s as in Section~\ref{Section:Product}.

Let $F_0$ be the smallest extension field of $\Q$ containing
the entries of $A(Y)$ and $\bigcup_{s=1}^n \Sp(\X{s})$.
We choose real numbers $\alpha_1, \ldots, \alpha_n$ that are algebraically independent over $F_0$, and let
\begin{equation*}
    \cXa = \left(\alpha_1\X{1}, \cdots, \alpha_n\X{n}\right).
\end{equation*}
Lindemann-Weierstrass theorem \cite[Page 872]{Lang2002} states that if $\beta_1,\ldots,\beta_n$
are algebraic numbers that are linearly independent over $\Q$, then $e^{\beta_1},\ldots, e^{\beta_n}$
are algebraically independent over $\overline{\Q}$, the algebraic closure of $\Q$.  Since $F_0 \subset \overline{\Q}$, it is always possible to find $n$ real numbers that are algebraically independent over $F_0$.

We consider the generalized Cartesian product $\gc{\cXa}{Y}$.
For $i=1,\ldots,h$, let $Y_i$ be the graph we get by adding a loop of weight $\alpha_s \la{i}{s}$ to vertex $s$ in $Y$, for $s=1,\ldots,n$.  (Note that $\alpha_s \la{i}{s} \in \Sp\left(\alpha_s\X{s}\right)$, so we are using the same construction as in Equation~(\ref{Eqn:AdjY_i}) for $\cXa$.)

For $r=1,\ldots,n$, let $\Y{i}{r}$ be the graph obtained from deleting the loop on vertex $r$ in $Y_i$.
For Example~\ref{Eg:GenCart}, we have

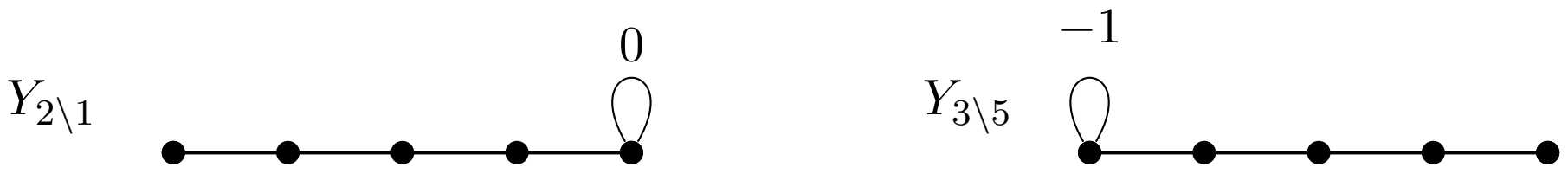
\begin{center}
\begin{tikzpicture}[scale=0.7, every node/.style={circle, fill=black, inner sep=1.8pt}]

\pgfmathsetmacro{\w}{1.25};
\pgfmathsetmacro{\h}{3};
\pgfmathsetmacro{\ax}{0};
\pgfmathsetmacro{\ay}{0};
\pgfmathsetmacro{\bx}{10};
\pgfmathsetmacro{\by}{0};

\node (a1) at (\ax, \ay) {};
\node (b1) at (\bx, \by) {};
\node (a5) at (\ax+4*\w, \ay) {};
\node (b5) at (\bx+4*\w, \by) {};

\draw (\ax-0.5*\w,\ay+0.5) coordinate[label=left:{$\Y{2}{1}$}];
\draw[thick] (\ax, \ay) node {} -- (\ax+\w, \ay) node {} -- (\ax+2*\w, \ay) node {} -- (\ax+3*\w, \ay) node {} -- (\ax+4*\w, \ay) node{};
\draw (a5) to[out=120, in=60, looseness=20] node[above, fill = none] {$0$} (a5);

\draw (\bx-0.5*\w,\by+0.5) coordinate[label=left:{$\Y{3}{5}$}];
\draw[thick] (\bx, \by) node {} -- (\bx+\w, \by) node {} -- (\bx+2*\w, \by) node {} -- (\bx+3*\w, \by) node {} -- (\bx+4*\w, \by) node{};
\draw (b1) to[out=120, in=60, looseness=20] node[above, fill = none] {$-1$} (b1);

\end{tikzpicture}
\end{center}

Let $F = F_0(\alpha_1, \dots, \alpha_n)$.
Then $\bigcup_{s = 1}^n \Sp \left(\alpha_s \X{s} \right) \subseteq F$.
%Note that $F \subset \R$.
The following lemma adapts Lemma~\ref{Lem:TinoLem2} using the notations for multiple base graphs. 
For completeness, we include the proof of this lemma, using the argument in \cite{tinopaper}.

\begin{lemma}\label{Lem:Irreducible}
If  $\la{i}{r}\neq 0$ and $\Y{i}{r}$ is controllable at $r$, then $\phi(Y_i,t)$ is irreducible over $F$.
\end{lemma}
\begin{proof}
Using the linearity of determinant in the $r^{\textrm{th}}$ row and Laplace expansion, we get
\begin{equation*}
    \phi(Y_i,t) = \phi(\Y{i}{r},t)- \alpha_r \la{i}{r} \phi(Y_i\backslash r,t).
\end{equation*}
Let $F_{r} = F_0( \alpha_s : s \neq r)$.
Then both $\phi(\Y{i}{r},t)$ and $\phi(Y_i\backslash r,t)$ are polynomials in $F_r[t]$, and
\begin{equation*}
    \phi(Y_i,t) \in F_r[\alpha_r,t]=F_r[\alpha_r][t].
\end{equation*}

Note that $F_r[\alpha_r]$ is a unique factorization domain and $F$ is its field of fraction.
By Gauss Lemma \cite[Section 9.3]{DummitFoote2004}, if $\phi(Y_i,t)$ is reducible over $F$ then it is reducible over $F_r[\alpha_r]$. 

Suppose there exist polynomials $p(\alpha_r,t), q(\alpha_r,t) \in F_r[\alpha_r,t]$ such that
\begin{equation*}
    \phi(Y_i,t) = p(\alpha_r,t) q(\alpha_r,t).
\end{equation*}
As $\phi(Y_i,t)$ is linear in $\alpha_r$, without loss of generality, we have
$p(\alpha_r,t) =f(t)$  and $q(\alpha_r,t)=g_1(t)+\alpha_r g_2(t)$, for some $f(t),g_1(t), g_2(t) \in F_r[t]$. Then
\begin{equation*}
\phi(Y_i,t) = f(t)g_1(t) +\alpha_r f(t)g_2(t),
\end{equation*}
which implies $\phi(\Y{i}{r},t)=f(t)g_1(t)$ and $\la{i}{r}\phi(Y_i\backslash r,t) = -f(t)g_2(t)$.
Note that $Y_i\backslash r$ and $\left(\Y{i}{r}\right)\backslash r$ are the same graph.
Since $\Y{i}{r}$ is controllable at $r$, $\phi(\Y{i}{r},t)$ and $\phi(Y_i\backslash r,t)$ are coprime.
We conclude that $f(t)=p(\alpha_r,t)$ has degree $0$, and by Gauss Lemma, $\phi(Y_i,t)$ is irreducible over $F$. 
\end{proof}

\begin{theorem}\label{Thm:Controllable}
Suppose the adjacency matrices of $\X{1},\ldots, \X{n}$ pairwise commute and $Y$ has no loop.
If, for each $i$, there exists $r$ such that $\la{i}{r}\neq 0$ and $\Y{i}{r}$ is controllable at $r$, then Conditions~(\ref{Conda}) and (\ref{Condb}) of Theorem~\ref{Thm:Approximation} hold for $\gc{\cXa}{Y}$.
\end{theorem}
\begin{proof}
Condition~(\ref{Conda}) follows from Lemma~\ref{Lem:Irreducible}.

Note that for $s=1,\ldots,n$
\begin{equation*}
    \Sp\left(\alpha_s\X{s}\right) = \left\{\alpha_s\la{1}{s},\ldots, \alpha_s\la{h}{s} \right\}.
\end{equation*}
Since $\alpha_1,\ldots, \alpha_n$ are algebraically independent over $F_0$, we have 
\begin{equation*}
    \Spn_{\Q} \Sp\left(\alpha_s\X{s}\right) \ \bigcap\ \Spn_{\Q}\left( \bigcup_{w\neq s} \Sp\left(\alpha_w\X{w}\right)\right) = \{0\}.
\end{equation*}
As $\Tr(\adj{Y})=0$ and 
\begin{equation*}
    \Spn_{\Q} \left\{\Tr \left(\adj{Y}\right)\right\} \ \bigcap \ \Spn_{\Q}\left( \bigcup_{w=1}^n \Sp\left(\alpha_w\X{w}\right)\right) = \{0\},
\end{equation*}
so Condition~(\ref{Condb}) holds.
\end{proof}

\ignore{
\begin{example}
Suppose the adjacency matrices of $\X{1},\ldots, \X{n}$ pairwise commute, and $Y$ is a path on
$p-1$ vertices, for some prime $p>2$.
Then $Y$ is controllable at any vertex, see
\cite[Appendix 3]{GodsilKirklandSeveriniSmith2012}.  
If for each $i$, there is some $s$ such that $\la{i}{s} \neq 0$ then layer-wise approximation
occurs in $\gc{\cXa}{Y}$.

Suppose there is an $i$ such that $\la{i}{s}=0$, for all $s$. 
Then $Y_i=Y$ and its characteristic polynomial is irreducible over $\Q$.  In this case,  
Conditions~(\ref{Conda}) and (\ref{Condb}) of Theorem~\ref{Thm:Approximation} hold if $\X{1},\ldots, \X{n}$ are all integral.
\end{example}
}

\begin{corollary}\label{Cor:PathBranches}
    If $\adj{\X{1}}$ is invertible, then Conditions~(\ref{Conda}) and (\ref{Condb}) in Theorem~\ref{Thm:Approximation} hold for $\gc{\cXa}{P_n}$. 
\end{corollary}
\begin{proof}
For $i=1,\ldots,h$, the adjacency matrix of $\Y{i}{1}$ is the Jacobi matrix
\begin{equation*}
    \bmat{0&1&0&\cdots &0\\1&\la{i}{2}&1&\cdots&0\\0&1&\la{i}{3}&\ldots&0\\&\ddots&\ddots&\ddots&&\\0&0&0&\ldots&\la{i}{n}}.
\end{equation*}
    By Lemma 2 of \cite{Hochstadt1967}, the eigenvalues of $Y_i \backslash 1$ strictly interlace the eigenvalues of $\Y{i}{1}$.  Hence $\phi(Y_i\backslash 1,t)$ and $\phi(\Y{i}{1},t)$ are coprime,  and $\Y{i}{1}$ is controllable at the vertex $1$.  We then apply Theorem~\ref{Thm:Controllable} with $r=1$ for each $i$.

\end{proof}

%%%%%%%%%%%%%%%%%%%%%%%%%%%%%%%%%%%%%%%%%%%%%%%%%%%%%%%%%%%%%%%%%%%%%%%%
\subsection{Puppet master}
\label{Subsection:Puppet}

We start with an example illustrating Corollary~\ref{Cor:PathBranches}.
Consider 
\begin{equation*}
    \gc{\left(\alpha_1 K_4, \overline{K}_4, \overline{K}_4,\overline{K}_4,\alpha_5 C_4\right)}{P_5},
\end{equation*}
where $\alpha_1$ and $\alpha_5$ are algebraically independent over $\Q$. 
Now $\Sp\left(\X{s}\right) \subset \Q$, for $s=1,\ldots,5$, so $F_0=\Q$ and $F=\Q(\alpha_1, \alpha_5)$.  
See Figure~\ref{figure:GenCartEx} for the unweighted version of this graph. The common eigenprojections of $\adj{\alpha_s\X{s}}$, for $s=1,\ldots,5$, are the same as the ones given in Example~\ref{Eg:GenCart}.

Since $\adj{K_4}$ is invertible, Corollary~\ref{Cor:PathBranches} and Theorem~\ref{Thm:Approximation} guarantee layer-wise 
approximation in the generalized Cartesian product.
In particular, if we take $B = \adj{C_4}$ and let $a$ and $b$ be an antipodal pair of vertices in $C_4$, then
pretty good state transfer occurs between $(a,1)$ and $(b,1)$ in the first layer. 

Strong cospectrality is a necessary condition for pretty good state transfer to occur between two vertices.   We say vertices $u$ and $v$ are {\em strongly cospectral} in a graph $X$ if 
\begin{equation*}
    P_i e_u = \pm P_i e_v
\end{equation*}
for each eigenprojection $P_i$ of $\adj{X}$.
It is interesting to observe that, while $a$ and $b$ are not strongly cospectral in $K_4$,
$(a,1)$ and $(b,1)$ are strongly cospectral in the layer containing $K_4$ in the generalized Cartesian product.   It is as if the $C_4$-layer reaches out to induce the strong cospectrality in
the $K_4$-layer.
In fact, this phenomenon is true in general.

\begin{theorem}
    Suppose the adjacency matrices of the graphs in 
\begin{equation*}
    \cX=\left(\X{1},\ldots,\X{n}\right) 
\end{equation*}
pairwise commute.  If $a$ and $b$ are strongly cospectral in $\X{s}$, for some $s$, then $(a,y)$ and $(b,y)$ are strongly cospectral in $\gc{\cX}{Y}$.
\end{theorem}
\begin{proof}
    Adapting the notations in Lemma~\ref{Lem:SpecDecomp}, we see each eigenprojection of
    $\X{s}$ is a sum of some of the $E_i$'s.  The strong cospectrality of $a$ and $b$ in $\X{s}$ ensures that $E_i e_a = \pm E_i e_b$, for $i=1,\ldots,h$.
    Whence
    \begin{equation*}
        \left(E_i\otimes F_{ij}\right)e_{(a,y)} = (E_i e_a)\otimes (F_{ij}e_y)
        =\pm (E_i e_b)\otimes (F_{ij}e_y) = \pm \left(E_i\otimes F_{ij}\right)e_{(b,y)},
    \end{equation*}
    for all $i,j$.
\end{proof}

\ignore{
\begin{figure}[H]
\centering
\begin{tikzpicture}[scale=0.7, every node/.style={circle, fill=black, inner sep=1.8pt}]
%    \node (a) at (0,0) {};
%    \node (b) at (1.5,0) {};
%    \node (c) at (1.5,1.5) {};
%    \node (d) at (0,1.5) {};
%    \draw (a) -- (b) -- (c) -- (d) -- cycle;
%    \draw (a) -- (c);
%    \draw (b) -- (d);
	
	\node (x1) at (5.5,0) {};
	\node (x2) at (6.5,0) {};
	\node (x3) at (7,1) {};
	\node (x4) at (7,2) {};
	\node (x5) at (6.5,3) {};
	\node (x6) at (5.5,3) {};
	\node (x7) at (5,2) {};
	\node (x8) at (5,1) {};
	
	\draw (x1) -- (x2) -- (x3) -- (x4) -- (x5) -- (x6) -- (x7) -- (x8) -- (x1);
	
	% Define the 8 nodes using a loop for cleaner code
    \node (z1) at (0.5,0) {};
    \node (z2) at (1.5,0) {};
    \node (z3) at (2,1) {};
    \node (z4) at (2,2) {};
    \node (z5) at (1.5,3) {};
    \node (z6) at (0.5,3) {};
    \node (z7) at (0,2) {};
    \node (z8) at (0,1) {};
	
    % Nested loop to draw edges between every pair of nodes
    \foreach \i in {1,...,7} {
        \foreach \j in {\i,...,8} {
            \draw (z\i) -- (z\j);
        }
    }
	
	\draw[blue, bend left=25] (x1) to (z1);
	\draw[blue, bend left=25] (x2) to (z2);
	\draw[blue, bend left=25] (x3) to (z3);
	\draw[blue, bend right=25] (x4) to (z4);
	\draw[blue, bend right=25] (x5) to (z5);
	\draw[blue, bend right=25] (x6) to (z6);
	\draw[blue, bend right=25] (x7) to (z7);
	\draw[blue, bend left=25] (x8) to (z8);

\end{tikzpicture}
\caption{An example of the construction described in Theorem \ref{theo:generalized_cartesian_with_paths} with $C_8$ and $K_8$. The curved blue edges represent connections made by $P_n$ for fixed $n$. The graph $C_8$ induces strong cospectrality and pretty good state transfer in $K_8$.}
\label{figure:puppet_C8_K8}
\end{figure}
}

%%%%%%%%%%%%%%%%%%%%%%%%%%%%%%%%%%%%%%%%%%%%%%%%%%%%%%%%%%%%%%%%%%%%%%%%
\subsection{Deconstructing the hypercube}
\label{Subsection:Cube}

Theorem~\ref{Thm:Approximation} allows us to approximate any linear combination of the adjacency
matrices of the base graphs.  We will utilize this powerful feature to construct an infinite family of
generalized Cartesian products that have layer-wise $\epsilon$-uniform mixing, 
pairwise pretty good state transfer and pairwise pretty good fraction revival within each layer.
We will define these quantun walk phenomena before describing the construction.

We say a matrix is {\em flat} if all its entries have the same absolute value.
The quantum walk on a graph $X$ admits {\em instantaneous uniform mixing} at time $\tau$ if 
$U_X(\tau)$ is flat, and it admits {\em $\epsilon$-uniform mixing} if $U_X(t)$ can get arbitrarily close to a flat matrix. 

{\em Fraction revival} occurs from $a$ to $b$ at time $\tau$ if there exists $\gamma_1, \gamma_2\in \C$
such that $U(\tau) e_a = \gamma_1 e_a+\gamma_2 e_b$.  Perfect state transfer is a special case of fractional revival where $\gamma_1=0$.  Pretty good fractional revival means that $U(t)e_a$ can get arbitrarily close to a state in $\Spn_{\C}\{e_a, e_b\}$.

It is known that, for $m\geq 1$, the $m$-cube has instantaneous uniform mixing at time $\frac{\pi}{4}$
 \cite{quantumwalksonthehypercube}, perfect state transfer between antipodal vertices at time $\frac{\pi}{2}$ \cite{PhysRevLett.92.187902}, but it does not have fractional revival \cite{ChanEtAl2020FR}.

For $m\geq 1$, the $m$-cube is a Cayley graph on the abelian group $\Z_2^m$.
To simplify the notations, we write each element of $\Z_2^m$ as a binary string of length $m$.
For $s=1,\ldots,m$, let $w_s$ be the element in $\Z_2^m$ that has 1 in its $s^{\textrm{th}}$ position and 0 otherwise.  The $m$-cube is a Cayley graph on $\Z_2^m$ with connection set
${\mathcal C}=\{w_1,\ldots, w_m\}$, that is, two vertices $\mu_1$ and $\mu_2$ are adjacent
if and only if $\mu_1-\mu_2 \in {\mathcal C}$.

For $s=1,\ldots,m$, let $\X{s}$ be the Cayley graph on $\Z_2^m$
with connection set $\{w_s\}$.  Then each $\X{s}$ is a perfect matching on $\Z_2^m$, and 
the adjacency matrix of the $m$-cube is
\begin{equation*}
    \sum_{s=1}^m \adj{\X{s}}.
\end{equation*}
Since each $\X{s}$ is a Cayley graph on $\Z_2^m$, their adjacency matrices are simultaneously diagonalizable.
Note that $\Sp(\X{s})=\{-1,1\}$, for $s=1,\ldots,m$, so $F_0=\Q$. 

Let $n\geq m$, and 
\begin{equation*}
    \cXa = \left(\alpha_1\X{1},\ldots,\alpha_m\X{m}, \overline{K}_{2^m}, \ldots,\overline{K}_{2^m}\right),
\end{equation*}
where $\alpha_1, \ldots, \alpha_m$ are algebraically independent over $\Q$.
As $\adj{\X{1}}$ is invertible, Corollary~\ref{Cor:PathBranches} applies when $Y=P_n$.

%See Figure~\ref{figure:cube_matchings} for the $m$-cube and $\gc{\cXa}{P_n}$ with $m=3$.

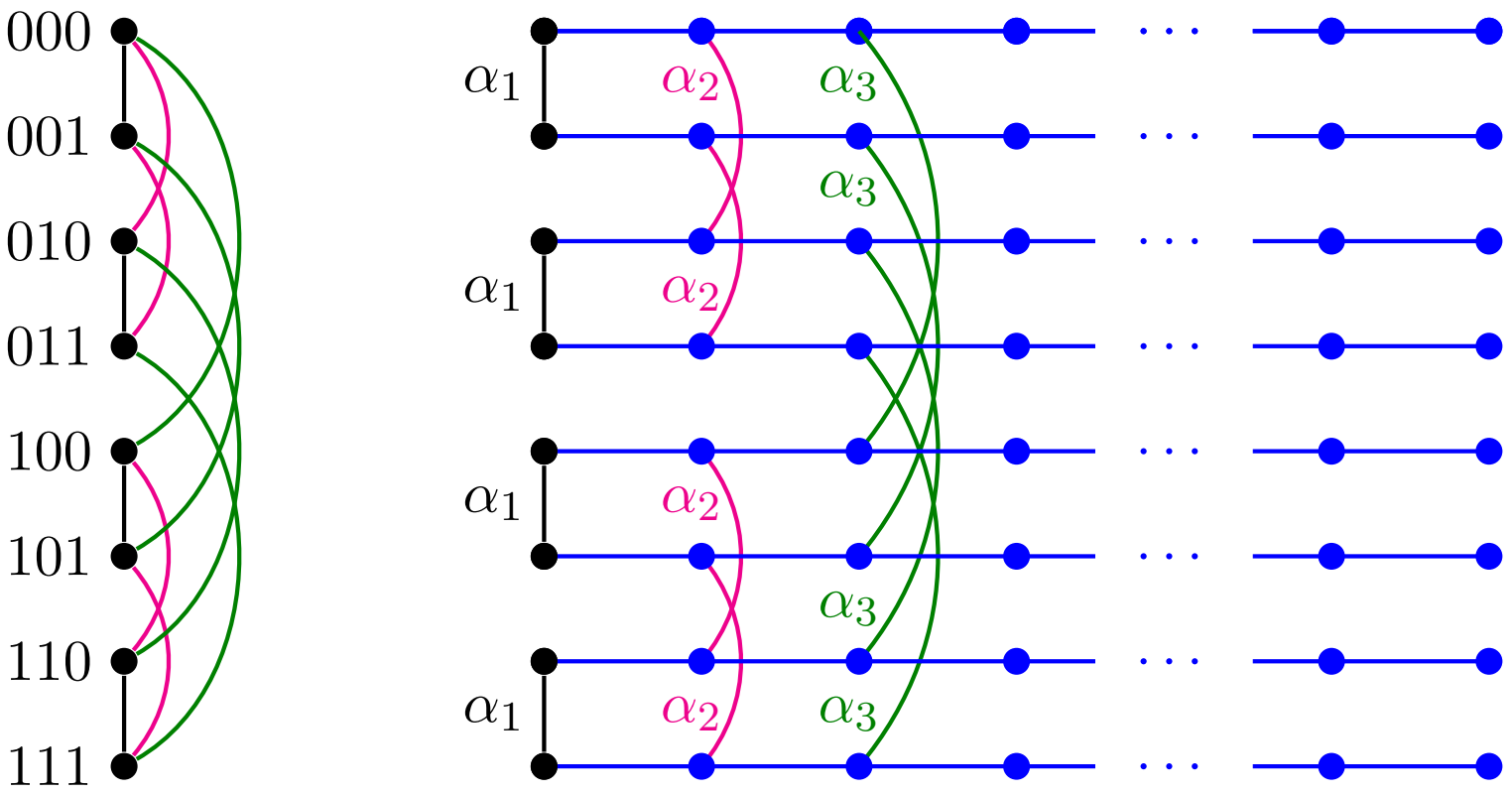
\begin{figure}[H]
\centering
\begin{tikzpicture}[scale=0.7, every node/.style={circle, fill=black, inner sep=1.8pt}]

\pgfmathsetmacro{\ax}{0};
\pgfmathsetmacro{\ay}{7};
\pgfmathsetmacro{\bx}{4};
\pgfmathsetmacro{\by}{7};
\pgfmathsetmacro{\w}{1.5};
\pgfmathsetmacro{\h}{1};
    
\node[label=left:{$000$}] (a000) at (\ax, \ay) {};
\node[label=left:{$001$}] (a001) at (\ax, \ay-\h) {};
\node[label=left:{$010$}] (a010) at (\ax, \ay-2*\h) {};
\node[label=left:{$011$}] (a011) at (\ax, \ay-3*\h) {};
\node[label=left:{$100$}] (a100) at (\ax, \ay-4*\h) {};
\node[label=left:{$101$}] (a101) at (\ax, \ay-5*\h) {};
\node[label=left:{$110$}] (a110) at (\ax, \ay-6*\h) {};
\node[label=left:{$111$}] (a111) at (\ax, \ay-7*\h) {};

\draw[thick] (a000)--(a001);
\draw[thick] (a010)--(a011);
\draw[thick] (a100)--(a101);
\draw[thick] (a110)--(a111);
\draw[magenta, thick, bend left=40] (a000)to(a010);
\draw[magenta, thick, bend left=40] (a001)to(a011);
\draw[magenta, thick, bend left=40] (a100)to(a110);
\draw[magenta, thick, bend left=40] (a101)to(a111);
\draw[green!50!black, thick, bend left=60] (a000)to(a100);
\draw[green!50!black, thick, bend left=60] (a001)to(a101);
\draw[green!50!black, thick, bend left=60] (a010)to(a110);
\draw[green!50!black, thick, bend left=60] (a011)to(a111);

\node (b000) at (\bx, \by) {};
\node (b001) at (\bx, \by-\h) {};
\node (b010) at (\bx, \by-2*\h) {};
\node (b011) at (\bx, \by-3*\h) {};
\node (b100) at (\bx, \by-4*\h) {};
\node (b101) at (\bx, \by-5*\h) {};
\node (b110) at (\bx, \by-6*\h) {};
\node (b111) at (\bx, \by-7*\h) {};
\draw[thick] (b000)--(b001) node[fill=none, midway, left] {$\alpha_1$};
\draw[thick] (b010)--(b011) node[fill=none, midway, left] {$\alpha_1$};
\draw[thick] (b100)--(b101) node[fill=none, midway, left] {$\alpha_1$};
\draw[thick] (b110)--(b111) node[fill=none, midway, left] {$\alpha_1$};

\draw[thick, blue] (\bx, \by) node {} -- (\bx+\w, \by) node[fill=blue] {} -- (\bx+2*\w, \by) node[fill=blue] {} -- (\bx+3*\w, \by) node[fill=blue] {} -- (\bx+3.5*\w, \by);
\node[fill=none] at (\bx+4*\w,\by) {\bl{$\dots$}};
\draw[thick, blue] (\bx+4.5*\w, \by) -- (\bx+5*\w,\by) node[fill=blue] {} -- (\bx+6*\w, \by) node[fill=blue] {};
\draw[magenta, thick, bend left=40] (\bx+\w, \by)to(\bx+\w, \by-2*\h);
\draw[magenta] (\bx+1.25*\w, \by-0.5*\h) node[fill=none, left]{$\alpha_2$};
\draw[magenta, thick, bend left=40] (\bx+\w, \by-\h)to(\bx+\w, \by-3*\h);
\draw[magenta] (\bx+1.25*\w, \by-2.5*\h) node[fill=none, left]{$\alpha_2$};
\draw[magenta, thick, bend left=40] (\bx+\w, \by-4*\h)to(\bx+\w, \by-6*\h)(\bx+\w, \by-3*\h);
\draw[magenta] (\bx+1.25*\w, \by-4.5*\h) node[fill=none, left]{$\alpha_2$};
\draw[magenta, thick, bend left=40] (\bx+\w, \by-5*\h)to(\bx+\w, \by-7*\h);
\draw[magenta] (\bx+1.25*\w, \by-6.5*\h) node[fill=none, left]{$\alpha_2$};

\draw[thick, blue] (\bx, \by) node {} -- (\bx+\w, \by) node[fill=blue] {} -- (\bx+2*\w, \by) node[fill=blue] {} -- (\bx+3*\w, \by) node[fill=blue] {} -- (\bx+3.5*\w, \by);
\node[fill=none] at (\bx+4*\w,\by) {\bl{$\dots$}};
\draw[thick, blue] (\bx+4.5*\w, \by) -- (\bx+5*\w,\by) node[fill=blue] {} -- (\bx+6*\w, \by) node[fill=blue] {};
\draw[green!50!black, thick, bend left=40] (\bx+2*\w, \by)to(\bx+2*\w, \by-4*\h);
\draw[green!50!black] (\bx+2.25*\w, \by-0.5*\h) node[fill=none, left]{$\alpha_3$};
\draw[green!50!black, thick, bend left=40] (\bx+2*\w, \by-\h)to(\bx+2*\w, \by-5*\h);
\draw[green!50!black] (\bx+2.25*\w, \by-1.5*\h) node[fill=none, left]{$\alpha_3$};
\draw[green!50!black, thick, bend left=40] (\bx+2*\w, \by-2*\h)to(\bx+2*\w, \by-6*\h);
\draw[green!50!black] (\bx+2.25*\w, \by-5.5*\h) node[fill=none, left]{$\alpha_3$};
\draw[green!50!black, thick, bend left=40] (\bx+2*\w, \by-3*\h)to(\bx+2*\w, \by-7*\h);
\draw[green!50!black] (\bx+2.25*\w, \by-6.5*\h) node[fill=none, left]{$\alpha_3$};

\draw[thick, blue] (\bx, \by-\h) node {} -- (\bx+\w, \by-\h) node[fill=blue] {} -- (\bx+2*\w, \by-\h) node[fill=blue] {} -- (\bx+3*\w, \by-\h) node[fill=blue] {} -- (\bx+3.5*\w, \by-\h);
\node[fill=none] at (\bx+4*\w,\by-\h) {\bl{$\dots$}};
\draw[thick, blue] (\bx+4.5*\w, \by-\h) -- (\bx+5*\w,\by-\h) node[fill=blue] {} -- (\bx+6*\w, \by-\h) node[fill=blue] {};

\draw[thick, blue] (\bx, \by-2*\h) node {} -- (\bx+\w, \by-2*\h) node[fill=blue] {} -- (\bx+2*\w, \by-2*\h) node[fill=blue] {} -- (\bx+3*\w, \by-2*\h) node[fill=blue] {} -- (\bx+3.5*\w, \by-2*\h);
\node[fill=none] at (\bx+4*\w,\by-2*\h) {\bl{$\dots$}};
\draw[thick, blue] (\bx+4.5*\w, \by-2*\h) -- (\bx+5*\w,\by-2*\h) node[fill=blue] {} -- (\bx+6*\w, \by-2*\h) node[fill=blue] {};

\draw[thick, blue] (\bx, \by-3*\h) node {} -- (\bx+\w, \by-3*\h) node[fill=blue] {} -- (\bx+2*\w, \by-3*\h) node[fill=blue] {} -- (\bx+3*\w, \by-3*\h) node[fill=blue] {} -- (\bx+3.5*\w, \by-3*\h);
\node[fill=none] at (\bx+4*\w,\by-3*\h) {\bl{$\dots$}};
\draw[thick, blue] (\bx+4.5*\w, \by-3*\h) -- (\bx+5*\w,\by-3*\h) node[fill=blue] {} -- (\bx+6*\w, \by-3*\h) node[fill=blue] {};

\draw[thick, blue] (\bx, \by-4*\h) node {} -- (\bx+\w, \by-4*\h) node[fill=blue] {} -- (\bx+2*\w, \by-4*\h) node[fill=blue] {} -- (\bx+3*\w, \by-4*\h) node[fill=blue] {} -- (\bx+3.5*\w, \by-4*\h);
\node[fill=none] at (\bx+4*\w,\by-4*\h) {\bl{$\dots$}};
\draw[thick, blue] (\bx+4.5*\w, \by-4*\h) -- (\bx+5*\w,\by-4*\h) node[fill=blue] {} -- (\bx+6*\w, \by-4*\h) node[fill=blue] {};

\draw[thick, blue] (\bx, \by-5*\h) node {} -- (\bx+\w, \by-5*\h) node[fill=blue] {} -- (\bx+2*\w, \by-5*\h) node[fill=blue] {} -- (\bx+3*\w, \by-5*\h) node[fill=blue] {} -- (\bx+3.5*\w, \by-5*\h);
\node[fill=none] at (\bx+4*\w,\by-5*\h) {\bl{$\dots$}};
\draw[thick, blue] (\bx+4.5*\w, \by-5*\h) -- (\bx+5*\w,\by-5*\h) node[fill=blue] {} -- (\bx+6*\w, \by-5*\h) node[fill=blue] {};

\draw[thick, blue] (\bx, \by-6*\h) node {} -- (\bx+\w, \by-6*\h) node[fill=blue] {} -- (\bx+2*\w, \by-6*\h) node[fill=blue] {} -- (\bx+3*\w, \by-6*\h) node[fill=blue] {} -- (\bx+3.5*\w, \by-6*\h);
\node[fill=none] at (\bx+4*\w,\by-6*\h) {\bl{$\dots$}};
\draw[thick, blue] (\bx+4.5*\w, \by-6*\h) -- (\bx+5*\w,\by-6*\h) node[fill=blue] {} -- (\bx+6*\w, \by-6*\h) node[fill=blue] {};

\draw[thick, blue] (\bx, \by-7*\h) node {} -- (\bx+\w, \by-7*\h) node[fill=blue] {} -- (\bx+2*\w, \by-7*\h) node[fill=blue] {} -- (\bx+3*\w, \by-7*\h) node[fill=blue] {} -- (\bx+3.5*\w, \by-7*\h);
\node[fill=none] at (\bx+4*\w,\by-7*\h) {\bl{$\dots$}};
\draw[thick, blue] (\bx+4.5*\w, \by-7*\h) -- (\bx+5*\w,\by-7*\h) node[fill=blue] {} -- (\bx+6*\w, \by-7*\h) node[fill=blue] {};
    
\end{tikzpicture}
\caption{The graph on the left is the $3$-cube, and the  one on the right is $\gc{\cXa}{P_n}$ with $m=3$.
This generalized Cartesian product has layer-wise $\epsilon$-uniform mixing, layer-wise universal pretty good state transfer, and layer-wise universal pretty good fractional revival.}
\label{figure:cube_matchings}
\end{figure}

%%%%%%%%%%%%%%%%%%%%%%%%%%%%%%%%%%%%%%%%%%%%%%%%%%%%%%%%%%%%%%%%%%%%%%%%
\subsubsection{Layer-wise $\epsilon$-uniform mixing}

For uniform mixing, we let $B$ be the adjacency matrix of the $m$-cube and $\tau=\frac{\pi}{4}$.  By Corollary~\ref{Cor:Approximation}, $U_{\gc{\cXa}{P_n}}(t)$ can get arbitrary close to 
\begin{equation*}
    U_B\left(\frac{\pi}{4}\right)\otimes I_n.
\end{equation*}  
For $\mu\in \Z_2^m$, $U_{\gc{\cXa}{P_n}}(t)e_{(\mu,y)}$ can get arbitrary close to a flat state restricted to the $y^{\textrm{th}}$ layer.   We say {\em layer-wise $\epsilon$-uniform mixing} occurs in $\gc{\cXa}{P_n}$.

If we start with the initial state
\begin{equation*}
    \sigma=\frac{1}{\sqrt{n}}\sum_{y=1}^n e_{(\mu,y)}
\end{equation*}
then $U_{\gc{\cXa}{P_n}}(t)\sigma$ can get arbitrary close to a flat state on $V_X \times V_Y$.

%%%%%%%%%%%%%%%%%%%%%%%%%%%%%%%%%%%%%%%%%%%%%%%%%%%%%%%%%%%%%%%%%%%%%%%%
\subsubsection{Layer-wise universal pretty good state transfer}

Pretty good state transfer (or pretty good fraction revival)
between $(\mu_1,y)$ and $(\mu_2,y)$ in $\gc{\cXa}{P_n}$ if and only if  
pretty good state transfer (or pretty good fraction revival) occurs between $(\zero,y)$ and $(\mu_1-\mu_2,y)$.

Now we want to show that there is pretty good state transfer between $(\zero,y)$ and $(\mu,y)$ in
$\gc{\cXa}{P_n}$, for any $\mu \in \Z_2^m$.
For any $\mu \in \Z_2^m$, let $S_{\mu} = \{j : \mu_j=1\}$. Then Cayley graph on $Z_2^m$ 
with connection set ${\mathcal C}_{\mu} = \{ w_j : j\in S_{\mu}\}$ is isomorphic to the
$\left\vert S_{\mu}\right\vert$-cube, in which $\zero$ and $\mu$ are antipodal vertices.
If we let 
\begin{equation*}
    B = \sum_{j \in S_{\mu}} \adj{\X{j}}
\end{equation*}
then $\left\vert U_B\left(\frac{\pi}{2}\right)_{\zero,\mu} \right\vert=1$.
It follows from Theorem~\ref{Thm:Approximation} that pretty good state transfer occurs
between $(\zero,y)$ and $(\mu, y)$, for any $y\in V_Y$.  We say that $\gc{\cXa}{P_n}$ achieves {\em layer-wise universal
pretty good state transfer}.

%%%%%%%%%%%%%%%%%%%%%%%%%%%%%%%%%%%%%%%%%%%%%%%%%%%%%%%%%%%%%%%%%%%%%%%%
\subsubsection{Layer-wise universal pretty good fractional revival}

Without loss of generality, let $\mu$ be the binary word of length $m$ that has its
first $k$ bits being $1$ followed by $(m-k)$ $0$-bits.

We want to show that the quantum walk using the Hamiltonian
\begin{equation*}
    B = \sum_{j=1}^k\alpha_j \adj{\X{j}}
\end{equation*}
achieves pretty good fractional revival between $\zero$ and $\mu$.

For $\beta \in \Z_2^m$, the vector
\begin{equation*}
   v_{\beta}:= \bigotimes_{s=1}^m \bmat{1\\ (-1)^{\beta_s}}
\end{equation*}
is an eigenvector of $B$ with eigenvalue
\begin{equation*}
    \lambda_{\beta}:= (-1)^{\beta_1}\alpha_1+\cdots +(-1)^{\beta_k}\alpha_k.
\end{equation*}
Since $\alpha_1, \ldots, \alpha_k$ are linearly independent over $\Q$, 
we have $\lambda_{\beta} = \lambda_{\beta'}$ if and only if 
\begin{equation*}
\beta_j=\beta'_j, \quad  \text{for $j=1,\ldots,k$.}
\end{equation*}
Note that the $\zero$-entry and the $\mu$-entry of $v_{\beta}$ differ by a factor of 
\begin{equation*}
    (-1)^{\beta_1+\ldots +\beta_k}.
\end{equation*}
From now on, we may denote the eigenvalue $\lambda_{\beta}$ as $\lambda_{\ob}$ where $\ob$ is the binary string consisting of the first $k$-bits of $\beta$.

Let $E_{\ob}$ be the eigenprojection onto the $\lambda_{\ob}$-eigenspace of $B$.
Then
\begin{equation*}
    \left(E_{\ob}\right) e_{\zero} = (-1)^{\beta_1+\ldots \beta_k} \left(E_{\ob}\right) e_{\mu}.
\end{equation*}
We conclude that $\zero$ and $\mu$ are strongly cospectral with respect to $B$.
Define
\begin{equation*}
    \Phi_+ = \left\{\lambda_{\ob} : \beta_1+\ldots +\beta_k \equiv 0 \pmod{2} \right\}
\end{equation*}
and 
\begin{equation*}
    \Phi_- = \left\{\lambda_{\ob} : \beta_1+\ldots +\beta_k \equiv 1 \pmod{2} \right\}.
\end{equation*}
Note that $\Phi_+ \bigcup \Phi_- = \left\{\lambda_{\ob} : \ob \in \Z_2^k\right\}$ is the spectrum of $B$.

Applying Theorem~2.4 of \cite{PGFR}, there is pretty good fractional revival between $\zero$ and $\mu$ if and only if, for any $\left\{l_{\ob} : \ob \in \Z_2^k\right\} \subset \Z$,
the equations
\begin{equation*}
       \sum_{\lambda_{\ob} \in \Phi_+ \cup \Phi_-} \l_{\ob} \lambda_{\ob}  = 0 \quad \text{and} \quad
     \sum_{\lambda_{\ob} \in \Phi_+\cup \Phi_-} \l_{\ob}   = 0
\end{equation*}
imply 
\begin{equation*}
  \sum_{\lambda_{\ob} \in \Phi_-} l_{\ob}   \neq \pm 1.
\end{equation*}

\begin{lemma}\label{Lem:PGFRinB}
Let $\mu$ and $B$ be defined as above.  Pretty good fractional revival occurs between $\zero$ and $\mu$.
\end{lemma}
\begin{proof}
We assume, by contradiction, that there exists $\left\{l_{\ob} : \ob \in \Z_2^k\right\} \subset \Z$ satisfying
\begin{eqnarray}
&& \sum_{\lambda_{\ob} \in \Phi_+ \cup \Phi_-} l_{\ob}\left((-1)^{\beta_1}\alpha_1+\cdots +(-1)^{\beta_k}\alpha_k \right) =0 
\label{Eqn:ob},\\
&& \sum_{\lambda_{\ob} \in \Phi_+\cup \Phi_-} l_{\ob} = 0, \quad \text{and}  \label{Eqn:all}\\
&& \sum_{\lambda_{\ob} \in \Phi_-} l_{\ob} = \pm 1. \label{Eqn:-}
\end{eqnarray}
Since the $\alpha_j$'s are linearly independent over $\Q$, Equation~(\ref{Eqn:ob}) gives 
\begin{equation*}
    \sum_{\ob \text{ s.t. } \beta_j=0} l_{\ob} -
    \sum_{\ob \text{ s.t. } \beta_j=1} l_{\ob} = 0,
\end{equation*}  
and together with Equation~(\ref{Eqn:all}), we get
\begin{equation*}
    \sum_{\ob \text{ s.t. } \beta_j=1} l_{\ob} =\sum_{\lambda_{\ob} \in \Phi_+\cup \Phi_-} \beta_j  l_{\ob} =  0,
\end{equation*}
for $j=1,\ldots,k$.
Hence 
\begin{equation*}
     \sum_{\lambda_{\ob} \in \Phi_+\cup \Phi_-} \left(\sum_{j=1}^k \beta_j\right) l_{\ob}=0.
\end{equation*}
Adding this equation to Equation~(\ref{Eqn:-}) yields
\begin{equation*}
    \sum_{\lambda_{\ob} \in \Phi_+} \left(\beta_1+\cdots+\beta_k\right) l_{\ob} +\sum_{\lambda_{\ob} \in \Phi_-} \left(\beta_1+\cdots+\beta_k+1\right) l_{\ob} =\pm 1.
\end{equation*}
It follows from the definitions of $\Phi_+$ and $\Phi_-$ that the right-hand side is even, but the left-hand side is odd.  So it is impossible for
Equations~(\ref{Eqn:ob}), (\ref{Eqn:all}) and (\ref{Eqn:-}) to hold when the $l_{\ob}$'s are integers.
By Theorem~2.4 of \cite{PGFR}, there is pretty good fractional revival between $\zero$ and $\mu$.

\end{proof}

It follows from Theorem~\ref{Thm:Approximation} that pretty good fractional revival occurs
between $(\zero,y)$ and $(\mu, y)$, for any $y\in V_Y$.  We say that $\gc{\cXa}{P_n}$ achieves {\em layer-wise universal
pretty good fractional revival}.

%%%%%%%%%%%%%%%%%%%%%%%%%%%%%%%%%%%%%%%%%%%%%%%%%%%%%%%%%%%%%%%%%%%%%%%%
%%%%%%%%%%%%%%%%%%%%%%%%%%%%%%%%%%%%%%%%%%%%%%%%%%%%%%%%%%%%%%%%%%%%%%%%
\section{Concluding remarks}
\label{Section:Conclusion}

This paper provides conditions on the generalized Cartesian product 
$\gc{\cXa}{Y}$ that enable layer-wise approximation of the base graphs. 
If $B$ is any linear combination of 
the adjacency matrices of the graphs in $\cX$, then it is possible for
the restriction of the transition matrix $\gc{\cXa}{Y}$ to any layer to get arbitrarily close to any instance of the quantum walk with $B$ as the Hamiltonian.
The versatility of this setting allows us to construct an infinite family of generalized
Cartesian products that exhibit layer-wise $\epsilon$-uniform mixing, layer-wise universal pretty good state transfer, and layer-wise universal pretty good fractional revival.  

While demonstrating what is theoretically possible for quantum walks on generalized Cartesian products, our constructions are not practical in physical settings.  First, the non-constructive nature of the Kronecker's approximation theorem does not give an explicit readout time for a chosen error margin.  Also, it will be challenging, if at all possible, to tune
the weights in $\cXa$ that are algebraically independent over $F_0$.

A natural direction is to find perturbation schemes that achieve high-fidelity approximations rather than arbitrarily close to perfect approximations.
Building on the work in \cite{kay2025strengthweakcoupling, PGSTedge}, the first author 
analyzed the effect of assigning a weak weight to key branch edges in 
the rooted product $\rt{X}{P_n}$ \cite{addisonpaper}. For a weak weight $\delta \ll 1$, he provided an explicit readout time that meets an error tolerance of $O(\delta^2)$.
We call for further studies on perturbation methods that yield efficient approximations with prescribed error margins.

%%%%%%%%%%%%%%%%%%%%%%%%%%%%%%%%%%%%%%%%%%%%%%%%%%%%%%%%%%%%%%%%%%%%%%%%
%%%%%%%%%%%%%%%%%%%%%%%%%%%%%%%%%%%%%%%%%%%%%%%%%%%%%%%%%%%%%%%%%%%%%%%%
\subsection*{Acknowledgements}
The authors wish to thank Christino Tamon for many useful discussions.  The second author gratefully acknowledges the support of the NSERC Grant No. RGPIN-2026-06557.
 
While the authors acknowledge that their personal viewpoint on AI is as useful tool for learning and understand recent discoveries, and that AI is a regular part of their daily mathematical experience, all mathematical results given here are due to the authors.
None of the results in this paper came from AI outputs, though Gemini was helpful for finding references and previous research.

%%%%%%%%%%%%%%%%%%%%%%%%%%%%%%%%%%%%%%%%%%%%%%%%%%%%%%%%%%%%%%%%%%%%%%%%
%%%%%%%%%%%%%%%%%%%%%%%%%%%%%%%%%%%%%%%%%%%%%%%%%%%%%%%%%%%%%%%%%%%%%%%%
\bibliography{genrootprod_arxiv_v1}
\bibliographystyle{plain}

\end{document}